\documentclass[11pt,reqno]{amsart}

\usepackage[utf8]{inputenc}
\usepackage{graphicx}
\usepackage[dvipsnames]{xcolor}
\usepackage[colorlinks=true,linkcolor=BrickRed,citecolor=blue]{hyperref}
\usepackage{caption}
\usepackage{subcaption}
\usepackage{float}
\usepackage[width=150mm,top=35mm,bottom=25mm,bindingoffset=6mm]{geometry}
\usepackage{fancyhdr}
\usepackage{setspace}
\usepackage{amsmath}
\usepackage{amsthm}
\usepackage{amssymb}
\usepackage{mathrsfs}
\usepackage{amsfonts}
\usepackage{dsfont}
\usepackage[disable]{todonotes} 
\usepackage[shortlabels]{enumitem}
\usepackage{orcidlink}
\usepackage{mathtools}

\usepackage{tikz}
\usetikzlibrary{arrows.meta,positioning,calc,decorations.pathreplacing}

\graphicspath{ {images/} }

\DeclareMathOperator{\Hess}{Hess} 
\DeclareMathOperator{\Cov}{Cov} 

\newcommand{\E}{\mathbb{E}}

\renewcommand{\P}{\mathbb{P}}
\newcommand{\Z}{\mathbb{Z}}
\newcommand{\N}{\mathbb{N}}
\newcommand{\R}{\mathbb{R}}
\newcommand{\Q}{\mathbb{Q}}
\newcommand{\C}{\mathbb{C}}

\newcommand{\abs}[1]{|#1|}

\newcommand{\norm}[1]{\left\lVert#1\right\rVert}

\newcommand{\e}{\mathrm{e}}
\newcommand{\1}{\mathds{1}}
\newcommand{\dd}{\mathrm d}
\newcommand{\B}{\mathfrak{B}}
\newcommand{\F}{\mathscr{F}}

\newcommand{\dom}{\mathsf{Dom}}
\newcommand{\NN}{\mathbf{N}} 
\newcommand{\dist}{\mathsf{dist}}
\newcommand{\ran}{\mathsf{Ran}}
\newcommand{\spec}{\mathsf{spec}}
\newcommand{\Span}{\mathsf{span}}
\newcommand{\Ldiag}{L_{\text{diag}}}
\newcommand{\Fcount}{\mathscr{F}_{\mathrm{count}}}
\newcommand{\D}{\mathscr{D}}

\makeatletter
\newcommand{\customlabel}[2]{%
  \protect\phantomsection
  \def\@currentlabel{#2}%
  \label{#1}%
}
\makeatother

\newtheorem{definition}{Definition}[section]

\newtheorem{thm}[definition]{Theorem}
\newtheorem{coro}[definition]{Corollary}
\newtheorem{lem}[definition]{Lemma}
\newtheorem{lemma}[definition]{Lemma}
\newtheorem{prop}[definition]{Proposition}

\theoremstyle{remark}

\newtheorem*{rem}{Remark}

\numberwithin{equation}{section}  

\begin{document}

\title{Witten Laplacian method for Gibbs point processes: exponential decay of correlations}
\date\today
\author{Chan Yoon Jun\orcidlink{0000-0002-7071-2885}}
\address{Universität Augsburg, Department of Mathematics, D-86135 Augsburg, Germany}
\email{yoon.chan@uni-a.de}

\begin{abstract}
    We generalise the Witten Laplacian method by Helffer and Sj\"ostrand to Gibbs point processes and prove exponential decay of spatial correlations for Gibbs point processes in the continuum.
    The Gibbs point processes under consideration have nonnegative pair potentials satisfying a mild regularity condition.
    Using a Dirichlet form approach, we construct an operator intertwining the generator of the spatial birth-death process and the discrete gradient.
    This operator is then used to prove a covariance identity analogous to that of Helffer and Sj\"ostrand.
    With this operator, the sufficient condition for the Poincar\'e inequality given by Kondratiev, Kuna and Ohlerich can be seen as the natural condition to ensure that the constructed operator is strictly positive.
    A Combes-Thomas-type argument then shows that exponential decay of correlations follows from the distance of the spectrum to the origin.
\end{abstract}


\maketitle

\section{Introduction} 

We present in this paper a generalisation of the \emph{Witten Laplacian method}, first developed by Helffer and Sj\"ostrand in the 1990's \cite{HelfferSjostrand, Sjostrand_1996} for lattice systems with real-valued spins.
As we will see, despite the geometrical origin of the Witten Laplacian, we concentrate on the analysis of its spectral properties.
Consider a Gibbs measure $\nu$ on the state space $\R^\Gamma$, where $\Gamma\subset \Z^d$ is a bounded set.
Helffer and Sj\"ostrand introduced a covariance identity: for smooth functions with polynomial growth, $f,g\colon \R^\Gamma \to \R$,
\begin{equation*}
    \Cov_{\nu} (f,g) = \langle (A_\Phi^{(1)})^{-1} \nabla f, \nabla g \rangle,
\end{equation*}
where $(A_\Phi^{(1)})^{-1}$ is a differential operator unitarily equivalent to Witten Laplacian on one-forms, and $\langle \cdot,\cdot \rangle$ denotes the inner product on the space of square intergrable $\R^\Gamma$-valued functions, $L^2(\R^\Gamma,\R^\Gamma;\nu)$.
Building on this identity, numerous results on exponential decay of correlation and its asymptotics in the low temperature limit were obtained, see e.g.\ the works of Bach, Jecko, Helffer, M\o ller, Sj\"ostrand \cite{Bach_Jecko_Sjostrand,BachMoller,BachMoller_II,HelfferSjostrand,Sjostrand_1996} and references therein.
In the case of strictly convex Hamiltonian, the Brascamp-Lieb inequality also follows from this covariance identity, as remarked by Helffer \cite{Helffer_Remark_III} and Johnsen \cite{Johnsen}.

We prove a continuum analogue of this covariance identity for Gibbs point process on $\R^d$ interacting via a nonnegative pair potential.
To this end, we construct an operator $A$ as the continuum analog of $A_\Phi^{(1)}$.
As an application, we then prove the exponential decay of correlations.
Similar to the lattice case, the covariance identity turns the study of correlations into the study of spectral properties of the operator $A$.
Under a condition given by Kondratiev, Kuna and Ohlerich \cite{KKO}, we show that the spectrum of $A$ is bounded away from the origin, which allows us to use a Combes-Thomas-type argument to conclude exponential decay of correlations.
The construction of the operator $A$ turns out to give an alternative derivation of the coercivity identity (see Section \ref{sec:Coer_Id}) first appearing in the work of Kondratiev and Lytvynov \cite{Kondratiev_Lytvynov_2005} and later in a closer form in Kondratiev, Kuna and Ohlerich \cite{KKO}.

\subsection{Setting and main results}\label{sec:results}
The configuration space, $\NN$, is the space of locally finite, simple counting measures on $\R^d$.
A (point) configuration $\eta$ is an element $\eta$ of $\NN$, which can be written as sum of Dirac measures, $ \eta = \sum_{i=1}^N \delta_{x_i}$ for some $N\in \N\cup \{\infty\}$, see e.g.\ Daley and Vere-Jones \cite{DaleyJones032}.
A configuration is \emph{simple} if the points $x_i$ are  pairwise distinct.
We equip it with the vague topology, i.e.\ the coarsest topology such that for all continuous function with bounded support $f\in \mathscr{C}_0(\R^d)$, the mapping
\begin{equation*}
    \eta \mapsto \langle f, \eta \rangle \coloneqq \int f(x) \eta (\dd x) = \sum_{i=1}^{N} f(x_i)
\end{equation*}
is continuous.
In the following, we also identify any counting measure $ \eta = \sum_{i=1}^N \delta_{x_i}$ with a corresponding unordered set $\{x_i \mid i=1,\dots,N\}$, which allows us to write $\langle f, \eta \rangle = \sum_{x\in\eta} f(x)$.
The corresponding Borel $\sigma$-algebra is the $\sigma$-algebra generated by the sets $\{\eta \in\mathbf N\colon \eta(B) = k\}$, $B\in \B_\R$, $k\in \N_0$, see \cite[Chapter 9]{DaleyJones032}.
A point process is an $\mathbf{N}$-valued random variable.
Let $v\colon\R_+\to \R\cup \{\infty\}$ be a measurable even function that is bounded from below. 
A point process $\Phi$ on $\R^d$ is a Gibbs point process at activity $z>0$ and inverse temperature $\beta >0$ for the pair potential $v$ if, for every measurable test function $F\colon\R^d\times \mathbf N \to \R_+$, 
\begin{equation}
	\label{eq:GNZ}
	\E\Bigl[ \int_{\R^d} F(x,\Phi) \Phi(\dd x) \Bigr] = \int_{\R^d} \E\Bigl[ z\, \e^{ - \beta H(x \mid\Phi)} F(x,\Phi+\delta_x)\Bigr] \dd x,
\end{equation}
where 
\[
	H(x\mid\eta) = \begin{cases}
		\int_{\R^d} v(x-y) \eta(\dd y) &\quad\text{if } \int_{\R^d} |v(x-y)|\eta(\dd y) <\infty,\\
		\infty&\quad \text{else}. 
	\end{cases} 
\] 
Equation~\eqref{eq:GNZ} is called the GNZ equation, and it is equivalent to the DLR equation, see \cite{NZ_1979}.
In the following, we consider fixed temperature $\beta>0$ and absorb it into the potential.
Denote for $\rho \in \R$,
\begin{equation}
    \label{eq:C_rho}
    C_\rho \coloneqq \int_{\R^d} \abs{1-\e^{-v(x)}} \, \e^{\rho \abs{x}}.
\end{equation} 
The potential under consideration is a radial pair potential $v\colon\R_+ \to \R$ satisfying:
\begin{enumerate}
    \item[($C_\rho$)] \customlabel{assu:C_rho}{($C_\rho$)} For some $\rho>0$, we have $C_\rho<\infty$.
    \item[(P)] \customlabel{assu:positivity}{(P)} Positivity: $v\geq 0$ (to be more precise: non-negativity).
\end{enumerate}

A probability measure $\P$ on $\mathbf N$ is a Gibbs measure if it is the law of a Gibbs point process. 
The set of Gibbs measures at $z$ is denoted $\mathscr G(z)$, which is known to be a non-empty convex set if the potential satisfies \ref{assu:positivity} and $C_0<\infty$, see Ruelle's influential work \cite{Ruelle_Superstable} and Kuna \cite[Proposition 2.7.15]{Kuna_PhD_Thesis}.
The \emph{reduced Campbell measure}, $C_\mu^!$ \cite{DaleyJones032} is a measure on $\R^d \times \NN$ given by
\begin{equation}
    \label{def:reduced_Campbell}
    C_\mu^! \coloneqq \int_\NN \int_{\R^d} \1_{\{(x, \eta-\delta_x) \in \cdot\}} \eta(\dd x) \mu(\dd \eta) = \int_{\R^d} \int_\NN \1_{\{(x,\eta)\in\cdot\}} z \e^{-H(x\mid \eta)} \mu(\dd \eta) \dd x.
\end{equation}
We will use lower case letters for functions on $\NN$ and upper case letters for functions on $\R^d\times\NN$.

We consider the \emph{add-one cost operator}, also known as the discrete difference, $D$. 
Let $\mu$ be a Gibbs measure, the operator $D\colon \dom(D) \to L^2(\R^d\times\NN,C_\mu^!)$ is given by
\begin{align}
    Df (x,\eta) &\coloneqq D_x f(\eta) \coloneqq f(\eta + \delta_x) - f(\eta), \label{eq:D_def} \\
    \dom(D) &= \bigl\{ f\in L^2(\NN,\mu) \mid Df \in L^2(\R^d\times\NN,C_\mu^!) \bigr\}. \label{eq:dom_D}
\end{align}
The domain $\dom(D)$ is called the \emph{Sobolev space} associated with $D$ by Dello Schiavo, Herry and Suzuki \cite{DSHS}.

Furthermore, we need the following constants derived from the spectral gap criterion of Kondratiev, Kuna and Ohlerich \cite{KKO},
\begin{equation}
    \label{eq:lambda_spec_def}
    \lambda_{\mathrm{spec}}^{-1} \coloneqq \sup_{\substack{f\in L^2(\dd x)\\ \norm{f}_2=1}} \int_{\R^d} \int_{\R^d} f(x)f(y) (\e^{-v(x-y)} -1) \dd x \, \dd y.
\end{equation}
We use the convention that $\lambda_{\mathrm{spec}}=\infty$ if the right-hand side is zero.
We show that $\lambda_{\mathrm{spec}}^{-1} \geq 0$ in Lemma \ref{lem:lambda_positive}.
The first result is the following covariance identity.
\begin{thm}
    \label{thm:main_Cov_Id}
    Assume the pair potential $v$ satisfies \ref{assu:positivity} and  $C_0<\infty$, where $C_0$ is defined in \eqref{eq:C_rho}.
    Let $z\in(0,\lambda_{\mathrm{spec}})$ and $\mu\in \mathscr{G}(z)$ be an extremal Gibbs measure. 
    Then, there exists a self-adjoint operator $A$ on $L^2(C_\mu^!)$ such that it has bounded inverse and for $f,g\in\dom(D)$, the following covariance identity holds:
    \begin{equation}
        \label{eq:Cov_Id}
        \Cov_\mu (f,g) =  \langle A^{-1} D f, D g \rangle_{L^2(C_\mu^!)}.
    \end{equation}
\end{thm}

The second result is the exponential decay of correlation.
We call a function $f\in L^2(\NN,\mu)$ local if it only depends on a bounded region, that is, there exists a bounded Borel set $\Lambda_f \subset \R^d$ such that for all $\eta,\gamma \in \NN$ with $\eta(\cdot \cap \Lambda_f) = \gamma(\cdot \cap \Lambda_f)$, one has $f(\eta) = f(\gamma)$.
We write $\eta\vert_A := \eta(\cdot \cap A)$.

\begin{thm}
    \label{thm:main}
    Assume the pair potential $v$ satisfies the Assumptions \ref{assu:C_rho} and \ref{assu:positivity} for some $\rho_0>0$.
    Let $z\in (0,\lambda_{\mathrm{spec}})$, $\mu\in \mathscr{G}(z)$ be an extremal Gibbs measure, and $\dist$ be the Euclidean distance on $\R^d$.
    Let $f,g \in \dom(D)$ be measurable local functions, and $\Lambda_f, \Lambda_g \subset \R^d$ bounded measurable such that for all $\eta\in \NN$, $f(\eta) = f(\eta\vert_{\Lambda_f}),\, g(\eta) = g(\eta\vert_{\Lambda_g})$.
    Then, there exist constants $\rho \in (0,\rho_0)$ such that $z(\lambda_{\mathrm{spec}}^{-1}+C_\rho-C_0)<1$ and
    \begin{equation}
        \label{eq:Corr_Decay}
        \abs{\Cov_\mu(f,g)} \leq \e^{-\rho\, \dist(\Lambda_f,\Lambda_g)} \frac{1}{1-z(\lambda_{\mathrm{spec}}^{-1} + C_\rho-C_0)} \norm{Df}_{L^2(C_\mu^!)} \norm{Dg}_{L^2(C_\mu^!)}.
    \end{equation}
\end{thm}

We mention that G\"obel et al. \cite{GJMPPS} proved a similar exponential decay of correlation result via a different method, and in addition also uniqueness of Gibbs measures and strong spatial mixing.
In comparison, we work directly with infinite volume Gibbs measures, our bound uses $L^2$ norm instead of the continuum analogous of Liggett's triple norm by Bertini et al. \cite{BertiniCarncriniCesi} and has a simpler form with more explicit constants, while their result can be applied to a slightly generalised class of local functions and also gives approximate factorisation of correlation functions.
While both rely on the result of Kondratiev, Kuna and Ohlerich \cite{KKO}, our proof method is significantly different from theirs, which is build on the work of Bertini, Cancrini and Cesi \cite{BertiniCarncriniCesi}, which also traces back to Liggett's work on interacting particle systems \cite{Liggett85}.

As mentioned before, the proof is analogous to the Witten Laplacian method, where the discrete gradient $D$ plays the role of the exterior derivative.
A covariance identity of the form
\begin{equation*}
    \Cov_\mu (f,g) =  \langle D L^{-1} f, D g \rangle_{L^2(C_\mu^!)},
\end{equation*}
where $L$ is a suitable generator, is well-studied in stochastic analysis.
To apply $L^2$-methods, we need the operator $A$ to intertwine $L$.
The main difficulty of the proof lies in choosing a suitable intertwiner $A$ to play the role of $A_\Phi^{(1)}$, and showing that the spectrum of the operator is bounded away from $0$, i.e.\ $\mathsf{dist}(0,\mathsf{spec}(A))>0$, and a desired intertwining property.
It turns out that we can choose $A$ as a sum of a modified generator that acts ``diagonally'' and a bounded operator.
This allows us to adapt the method of Kondratiev and Lytvynov \cite{Kondratiev_Lytvynov_2005} to show that the modified generator is essentially self-adjoint and is positive.
The essential self-adjointness confirms that the domain we work on is indeed a core of a self-adjoint operator and thus simplifies the analysis.
The extremality of Gibbs is used to ensure that the kernel of the generator consists only of constant functions, which is crucial for the covariance identity to hold.

\subsection{Preliminaries}
Let us briefly recall the Witten Laplacian method on lattice spin systems.
Consider a lattice spin systems with real-valued spin on a finite $\Gamma \subset \Z^d$, a suitable Hamiltonian $\Phi\colon \R^\Gamma \to \R$, and let $\nu$ be the corresponding Gibbs measure on the state space $\R^\Gamma$.
In the following, we denote $\E_\nu[f]=\nu(f)=\int f \dd \nu$.
Consider the operators
\begin{align*}
    A_\Phi^{(0)} &= - \Delta + \langle \nabla \Phi, \nabla \cdot\, \rangle, \\
    A_\Phi^{(1)} &= A_\Phi^{(0)} \otimes \1 + \Hess \Phi \nonumber
\end{align*}
on $L^2(\R^\Gamma;\nu)$ respectively $L^2(\R^\Gamma,\R^\Gamma;\nu)$.
Here $\nabla$ is the gradient and $\Delta = \sum_i \partial_i^2$ is the Laplacian, and the inner product is defined by 
\begin{equation*}
    \langle F,G \rangle = \int_{\R^\Gamma} \sum_{i\in\Gamma} F_i(x) G_i(x) \nu(\dd x),
\end{equation*}
for $F,G\colon \R^\Gamma \to \R^\Gamma$ with components $F_i,G_i\colon \R^\Gamma\to\R,\,i\in\Gamma$ respectively.
As observed by Sj\"ostrand \cite{Sjostrand_1996}, these operators are unitary transformation of the \emph{Witten Laplacians} on $\R$- and $\R^{\Gamma}$-valued functions respectively, hence the name Witten Laplacian method.
We omit the explicit form of the Witten Laplacians in this paper, but we mention that they are constructed via geometrical methods, and were first introduced by Witten \cite{Witten} to study Morse inequalities on compact manifolds.
In the following, we are interested only on the spectral properties of the operators $A_\Phi^{(0)},A_\Phi^{(1)}$.
The operators $A_\Phi^{(0)},A_\Phi^{(1)}$ fulfill the \emph{intertwining relation}
\begin{equation}
    \label{eq:nabla_A_commute}
    \nabla A_\Phi^{(0)} = A_\Phi^{(1)} \nabla
\end{equation}
on a suitable subspace of $L^2(\R^\Gamma;\nu)$.
The foundation of the Witten Laplacian method is an identity linking the covariance with respect to the Gibbs measure $\nu$ to the Green function of $A_\Phi^{(1)}$.
We summarize here the presentation of Helffer \cite{helffer}.
We want to write covariance as inner product of gradients,
\begin{equation*}
    \Cov_{\nu} (f,g) = \langle \nabla u, \nabla g \rangle
\end{equation*}
for sufficiently regular test functions $f,g\colon\R^\Gamma\to\R$ and some function $u$ to be determined.
By integration by parts and $\nabla \nu(g)=0$ ($\nu(g)$ is a constant), we get
\begin{equation*}
    \langle \nabla u, \nabla g \rangle = \langle A_\Phi^{(0)} u, g- \nu(g) \rangle_{L^2(\nu)}.
\end{equation*}
Hence, $u$ is the solution of 
\begin{equation}
    \label{eq:Stein}
    f - \nu(f) = A_\Phi^{(0)} u.
\end{equation}
With the intertwining relation \eqref{eq:nabla_A_commute}, and assuming the existence of the solution, we get the covariance identity
\begin{equation}
    \label{eq:Cov_Id_lattice}
    \Cov_{\nu} (f,g) = \langle (A_\Phi^{(1)})^{-1} \nabla f, \nabla g \rangle,
\end{equation}
where $(A_\Phi^{(1)})^{-1}$ is the aforementioned Green's function.
This turns the estimate of the covariance into an estimate of the off-diagonal elements of the Green's function of $A_\Phi^{(1)}$, a classical problem in partial differential equations.
The second half of the Witten Laplacian method is to address this estimation of off-diagonal of Green's function using the \emph{Combes-Thomas estimate}, see e.g.\ the book of Aizenman and Warzel \cite{Aizenman_Warzel}.

We generalize the Witten Laplacian method to Gibbs point process in continuum.
The configuration space is the set of all locally finite, simple counting measures on $\R^d$.
The first difficulty comes from the fact that the configuration space is infinite dimensional and is not even a manifold.
Hence, there is no canonical differential structure.
This matters since the generator $A_\Phi^{(0)}$ is constructed as the generator of the Dirichlet form $\mathcal E = \langle \nabla \cdot, \nabla \cdot \rangle$, where the differential operator $\nabla$ is given by the differential structure under the natural identification of vector and covector bundles.
There are mainly two approaches to put a differential structure in the literature, corresponding to \emph{diffusion processes} and \emph{jump processes}.

The diffusion process approach was developed by Albeverio, Kondratiev and R\"ockner in the late nineties \cite{AKR98a,AKR98b}.
They constructed a Riemannian manifold-like structure, called the \emph{lift geometry}, in such a way that the generator in the free case is the second quantisation of the Laplacian $\Delta = \sum_{i=1}^d \partial_i^2$, i.e.\ $A_\Phi^{(0)} = \dd \Gamma(\Delta)$, see also \cite{Roeckner_survey}.
The corresponding process can be interpreted as a generalized Brownian motion on the configuration space. 
It is well-known that such generator, known as the free many-body Hamiltonian in mathematical physics, has $(-\infty,0]$ as its spectrum, see Reed and Simon \cite[Chapter VIII]{ReedSimonI} and Arai \cite[Theorem 4.9]{Arai}.
By the intertwining relation \eqref{eq:nabla_A_commute}, one can easily show that $\dist(\spec(A_\Phi^{(1)}),0)>0$ implies a spectral gap for $A_\Phi^{(0)}$.
Thus, we expect that the Witten Laplacian method to fail in the diffusion process approach, at least in the free case.

With the reasoning above, it is reasonable to focus on the \emph{jump process} approach.
Here, the discrete difference, or the \emph{add-one cost operator}, $D$ from \eqref{eq:D_def} and \eqref{eq:dom_D}, plays the role of the differential operator.
The resulting generator, which we denote by $-L$, is that of a spatial birth and death process in $\R^d$, as introduced by Preston \cite{Preston}.
In comparison to the diffusion case, in the Poissonian case, the generator is the second quantisation of the identity operator, and has nonnegative integers as its spectrum, see e.g.\ Kondratiev, Lytvynov and R\"ockner \cite{Kondratiev_Lytvynov_Roeckner_2004}.
In infinite volume, Kondratiev and Lytvynov \cite{Kondratiev_Lytvynov_2005} proved in the early 2000's the essential self-adjointness of $-L$ when the interacting potential---\footnote{All em-dashes in this article were human-generated. This is a reference to Terence Tao's talk titled ``Mathematics in the age of AI''.}which enters via the definition of the pre-Dirichlet form---is nonnegative.
In 2013, Kondratiev, Kuna and Ohlerich \cite{KKO} gave sufficient condition for the existence of a spectral gap.
Building on these results, we are able to construct an operator $A$ fulfilling an intertwining relation analogous to \eqref{eq:nabla_A_commute},
\begin{equation*}
    DL = AD.
\end{equation*}
We then show that $A$ is strictly positive. 
In particular, the distance between the origin and its spectrum is positive, 
\begin{equation*}
    \dist(0,\spec(A))>0,
\end{equation*}
which is an important ingredient of the Combes-Thomas argument.
We then show that a covariance identity analogous to \eqref{eq:Cov_Id_lattice} holds and every step of the Witten Laplacian method can be carried out with the constructed operator $A$, leading to an exponential decay of correlation for activity $z < \lambda_{\mathrm{spec}}^{-1}$, where $\lambda_{\mathrm{spec}}$ is defined in \eqref{eq:lambda_spec_def}.
A similar decay of correlation result is recently achieved by G\"obel et al.\ \cite{GJMPPS}, which also builds on the result of Kondratiev, Kuna and Ohlerich \cite{KKO}.
Their method follows closely the approach of Bertini, Cancrini and Cesi \cite{BertiniCarncriniCesi}, which traces back to methods developed by Liggett for interacting particle systems \cite{Liggett85}.
Our method is instead inspired by the work of Helffer and Sj\"ostrand, which relies more on the analysis of spectrum instead of the semigroup of the corresponding dynamics.
Furthermore, 
The construction of the operator $A$ also leads to an alternative derivation of the \emph{coercivity identity}, see Kondratiev, Kuna and Ohlerich \cite[Corollary 3.2]{KKO} and Section \ref{sec:Coer_Id} below.

\subsection{Other relevant results}
Interestingly, the operator $-A_\Phi^{(0)}$ is formally the generator of the Glauber-Langevin dynamics,
\begin{equation*}
    \dd X_t = - \nabla \Phi(X_t) \dd t + \sqrt{2} \,\dd W_t,
\end{equation*}
where $W_t$ is a standard Brownian motion.
This leads to a line of research pioneered by Stroock and Zegarlinski \cite{StroockZegarlinski92b,StroockZegarlinski92a}, 
which showed the equivalence of the log-Sobolev inequality, exponential relaxation to equilibrium of the corresponding dynamics, and spatial mixing of the Gibbs measures (Dobrushin uniqueness condition) for lattice spin systems with continuous spins.
This line of work were later developed by Yoshida \cite{Yoshida00,Yoshida01}, Martinelli and Olivieri \cite{Martinelli_Olivieri_I,Martinelli_Olivieri_II} and many others.
Intuitively, the spectral gap implies exponentially fast relaxation to equilibrium of the corresponding Glauber-Langevin dynamics.
This is then paired with \emph{finite speed of propagation}, which states that spatially separated regions take time proportional to the separation distance to correlate with each other via the dynamics, to show spatial mixing.
To close the cycle of implications, Stroock and Zegarlinski's program starts with a uniform log-Sobolev inequality for single-spin state space, then upgrade to the full log-Sobolev inequality via decomposition of the entropy, controlling the errors with mixing condition.
For Gibbs point processes in continuum, we mention the recent work of G\"obel et al.\ \cite{GJMPPS}, which extends partially the work of Bertini, Cancrini and Cesi \cite{BertiniCarncriniCesi} and Wu \cite{LMWu}, showing that spectral gap implies strong spatial mixing (and subsequently uniqueness of Gibbs measures) for exponentially decaying repulsive potentials, for activity range up to $\lambda_\mathrm{spec}$, see \eqref{eq:lambda_spec_def}.

The spatial birth-death process corresponding to a Gibbs measure has recently gathered some attention as well, for example, Dello Schiavo, Herry and Suzuki \cite{DSHS} developed the Wasserstein geometry on Poisson spaces and proved a number of functional inequalities for the Poissonian case, and Jahnel et al.\ \cite{JKSZ2,JKSZ1} proved a de Bruijn-type identity and a $L^1$-log-Sobolev inequality for Gibbs point process when the corresponding birth-rate is bounded.
The works of G\"obel et al.\ \cite{GJMPPS} and Bertini, Cancrini and Cesi \cite{BertiniCarncriniCesi} are also done with jump processes.

\subsection{Corresponding Markov processes for \texorpdfstring{$A$}{A}}
As we will see below, the operator $A$ has the form of $A_0-K$, where $-A_0$ is a generator of a spatial birth-death process with a frozen particle, and $K$ an integral operator with Mayer factor as its integral kernel.
One might wonder if $A$ is also a generator of a Markov semigroup, and perhaps even treat $K$ as a perturbation via some Feynman-Kac-type formula.
Unfortunately, it can be shown that the operator $A$ fails the first Beurling-Deny criterion, see e.g.\ Reed and Simon \cite[Theorem XIII.50]{ReedSimonIV}, and hence the semigroup $\e^{-tA}$ is not positive preserving.
    
\subsection{Connection to Stein's method}
We observe that the central equation \eqref{eq:Stein} is formally the Stein equation.
As we will see, the corresponding equation in our setting (cf.\ \eqref{eq:Cov_Id_intro_0}) matches formally the Stein equation used in Gibbs point process approximation by Schuhmacher and Stucki \cite{Schuhmacher_Stucki}.
This highlights a possible crossover between the probabilistic Stein's method and the analytical Witten Laplacian method.
For example, let $\mu_1,\mu_2$ be two Gibbs measures on a compact space $\mathcal{X}$ with different Papangelou intensities.
In the framework of Stein's method, Schuhmacher and Stucki bound the quantity
\begin{equation*}
   \Bigl\lvert \int L_{\mu_2} h_f (\eta) \mu_1(\dd \eta) \Bigr\rvert
\end{equation*}
using coupling, where $-L_{\mu_2}$ is the generator corresponding to $\mu_2$, and $h_f$ is the solution to the Stein equation, $f-\E_{\mu_2}[f]=L_{\mu_2} h$.
This quantity can also be bounded by showing that $L_{\mu_2}$ has a spectral gap as an operator on $L^2(\mu_1)$.
On the other hand, with $\mu$ as the Gibbs measure, the Combes-Thomas-type argument essentially shows that for $x\mapsto D_x(f-\E_\mu[f])(\eta)$ vanishing outside a bounded set, the image under $A^{-1}$ decays exponentially in $\abs{x}$,
\begin{equation*}
    \int \abs{\e^{\rho\,\abs{x}} A^{-1} D_x (f - \E_{\mu} [f])(\eta)}^2 C_\mu^!(\dd x \times \dd \eta) = \norm{\e^{\rho\, \abs{\cdot}} D_\cdot L^{-1} (f -\E_{\mu} [f])}_{L^2(C_\mu^!)} < \infty,
\end{equation*}
for some $\rho>0$, where $C_\mu^!$ is the reduced Campbell measure and we have used $A^{-1}D = D L^{-1}$ (to be justified in Section \ref{sec:DoC}).
Intuitively, Schuhmacher and Stucki's Stein factor is obtained by bounding $(x,\eta) \mapsto D_x L^{-1} (f -\E_{\mu} [f])(\eta)$ in supremum norm using coupling arguments.
It would be interesting to see if the exponential decay can also be obtained using probabilistic arguments.

\subsection{Organisation of the paper}
We discuss the main idea behind the proofs and introduce the relevant operators in Section \ref{sec:operators}.
There, the condition of Kondratiev, Kuna and Ohlerich, the connection to coercivity identity and the Witten Laplacians for lattice spin systems are discussed.
The technical proofs start in Section \ref{sec:core}, where we study the core of the operators introduced in the preceeding section.
The main technical part, verifying that $A$ is self-adjoint and has bounded inverse, is carried out in Section \ref{sec:ESA}.
We also show that $\lambda_{\mathrm{spec}}>0$ in Section \ref{sec:ESA}.
We prove the covariance identity in Section \ref{sec:DoC}, and use the results of previous sections to carry out the Combes-Thomas-type estimate to prove decay of correlation.
The identification of the domain \eqref{eq:dom_D} is done in Section \ref{sec:Cov_Id}.

\section{The Witten Laplacian method: an overview} \label{sec:operators}
In this section, we describe the generator of the spatial birth-death process in Section \ref{sec:generator}, which characterises the Dirichlet form and gives us a basic covariance identity.
Then, in Section \ref{sec:Witten_Laplacian_method}, we describe formally the adapted Witten Laplacian method for Gibbs point processes.
This also serves as an overview of proof strategy of the main theorems.
In Section \ref{sec:intertwiner}, we construct the candidate operator $A$ described in the Introduction.
In Section \ref{sec:Coer_Id} we compare the operator $A$ with the coercivity identity of Kondratiev et al.\ \cite{KKO} as well as the Witten Laplacian considered by Helffer and Sj\"ostrand.
To lighten the notation, we omit the base space from the $L^2$ spaces, e.g.\ we write $L^2(C_\mu^!)$ instead of $L^2(\R^d\times\NN,C_\mu^!)$.
In the rest of the paper, we always assume $C_0<\infty$, where $C_0$ is defiend in \eqref{eq:C_rho}.

\subsection{The formal generator} \label{sec:generator}
We start by considering the space of test functions, $\F$ to be the space of functions $g(N_{B_1}(\cdot),\dots,N_{B_n}(\cdot))$ for some $n\in\N, g\colon \N_0^n \to \R$ bounded and $B_1,\dots,B_n$ bounded Borel.
Here $N_B(\eta) = \eta(B)$.
The set $\F$ a dense subset of $L^2(\mu)$.
Note that Kondratiev and Lytvynov used a different space of test functions $\mathscr{FC}_b$, which is the space of functions $g(\langle f_1, \cdot\rangle, \dots,\langle f_n, \cdot\rangle )$ for some $n\in\N, g\in\mathscr{C}_b(\R^n)$ and $f_1,\dots,f_n\in \mathscr{C}_0(\R^d)$.
Here $C_b, C_0$ are the set of bounded respectively compactly supported continuous functions.
In finite volume, Wu has shown that the finite volume analogues of both are cores of the same operator \cite[Proposition 3.1]{LMWu}.
We show that this is also true in our setting in Section \ref{sec:core}.
Later, we will construct a countable set whose $\Span$ is a core.
For this, the domain of $g$ being $\N_0^n$ is more convenient.

We define the linear operator $L\colon \F \to L^2(\mu)$,
\begin{equation}
    \label{eq:formal_generator}
    L f (\eta) = -\int_{\R^d} \bigl(f(\eta+\delta_x) - f(\eta)\bigr) z \e^{-H(x\mid\eta)} \dd x - \sum_{x\in \eta} \bigl(f(\eta-\delta_x) - f(\eta)\bigr).
\end{equation}
This operator also arises as the formal generator of the pre-Dirichlet form associated to $D$ defined on $\mathscr{FC}_b$ treated by Kondratiev and Lytvynov \cite{Kondratiev_Lytvynov_2005}.
Furthermore, it represents the negative of the formal generator of a spatial birth-and-death process with unit death rate and with the Papangelou intensity $z \e^{-H(x\mid\eta)}$ as birth rate.
For a rigorous construction of a spatial birth-and-death process with this generator on a core, see e.g.\ the work of Jahnel et al.\ \cite{JKSZ1} in the case of infinite volume, or Wu \cite{LMWu} in the case of finite volume.
In the following, we will denote its \emph{Friedrichs extension} as $(\bar L,\dom(\bar L))$.
An operator $T$ is essentially self-adjoint if its closure $\bar T$ is self-adjoint; in other words, the domain of $T$ is a core of $\bar T$.
Without essential self-adjointness, a symmetric operator can have many self-adjoint extensions, or none at all.
The Friedrichs extension is a distinguished self-adjoint extension of a positive symmetric operator, see \cite[Theorem X.23]{ReedSimonII}.
The notation hints at $L$ being essentially self-adjoint, which we prove in Section \ref{sec:ESA}.
Essential self-adjointness reduces the analysis of $\bar L$ to that of $L$, whose domain $\F$ is more convenient to work with.

\subsection{The Witten Laplacian method} \label{sec:Witten_Laplacian_method}
The Witten Laplacian method starts from the covariance identity, formally for $f,g\in\dom(D)$,
\begin{align}
    &\Cov_\mu (f,g) = \langle f-\mu(f), g-\mu(g) \rangle_{L^2(\mu)} \nonumber \\
    & \quad =  \langle \bar L \bar L^{-1} (f-\mu(f)), g-\mu(g) \rangle_{L^2(\mu)} \nonumber \\
    & \quad =  \langle D \bar L^{-1} (f-\mu(f)), D (g-\mu(g)) \rangle_{L^2(C_\mu^!)}. \label{eq:Cov_Id_intro_0}
\end{align}
Here we have assumed that $\bar L$ is the generator corresponding to the Dirichlet form $\langle D \,\cdot\,, D\, \cdot \rangle$ and introduced its pseudo-inverse $\bar L^{-1}$, defined on $\mathsf{Ran}(\bar L)$.
Indeed, if 0 is an isolated eigenvalue of $\bar L$, which is implied by the existence of a spectral gap, then we have closed range, giving $\mathsf{Ran}(\bar L)=\overline{\mathsf{Ran}(\bar L)}=\mathsf{Ker}(\bar{L}^\ast)^\perp = \mathsf{Ker}(\bar L)^\perp$.
Here we have also used the fact that $\bar L$ is self-adjoint. 
Furthermore, extremal Gibbs implies that $\mathsf{Ker}(\bar L)$ consists only of constant functions, see e.g.\ Kondratiev and Lytvynov \cite[Corollary 5.1]{Kondratiev_Lytvynov_2005}, in particular $f-\mu(f)\in \mathsf{Ker}(\bar{L})^\perp$.
We discuss these in detail in Section \ref{sec:Cov_Id}.
Such covariance identities are known in stochastic analysis, see e.g.\ the book of Privault \cite{Privault_Book}.

To have a covariance identity analogous to \eqref{eq:Cov_Id_lattice}, we look for an operator on $L^2(C_\mu^!)$ such that 
\begin{equation}
    \label{eq:Cov_Id_intro}
    \Cov_\mu (f,g) =  \langle A^{-1} D (f-\mu(f)), D (g-\mu(g)) \rangle_{L^2(C_\mu^!)}
\end{equation}
holds.
Note that this identity is implied by the intertwining relation
\begin{equation}
    \label{eq:DL_AD}
    D L = A D,
\end{equation}
together with the existence of $A^{-1}$.
Assuming \eqref{eq:Cov_Id_intro} and $\mathsf{dist}(0,\mathsf{spec}(A))>0$, we can carry out a Combes-Thomas-type estimate, which requires two further ingredients.

\noindent First, let $f,g\in\dom(D)$ be local functions on $\NN$, and $\Lambda_f,\Lambda_g$ be bounded Borel sets such that $f=f(\cdot\mid_{\Lambda_f})$ and similarly for $g,\, \Lambda_g$.
Let $\psi=\min \{\mathsf{dist}(\cdot,\Lambda_f),R\}$ for the Euclidean distance $\dist$ on $\R^d$ and some $R>0$.
Observe that the multiplication operator $\e^{\rho\psi}$ is boundedly invertible, and for $\mathsf{dist}(x,\Lambda_f)<R$ we have
\[
    \e^{-\rho\psi(x)} D_x f(\eta) = D_x f(\eta).
\]
Second, we need that the conjugated operator 
\begin{equation*}
    A_\rho = \e^{\rho \psi} A \e^{-\rho \psi}
\end{equation*}
is a sufficiently small perturbation of $A$.
Then, the standard method \cite[Chapter V, Problem 4.8]{Kato} for normal operators yields a bound uniform in $R$,
\begin{equation}
    \label{eq:resolvent_bound_intro}
    \norm{A_\rho^{-1}} \leq \frac{1}{\mathsf{dist}\bigl(0,\mathsf{spec}(A)\bigr) - \norm{A-A_\rho}},
\end{equation}
and Theorem \ref{thm:main} follows from combining the ingredients above:
\begin{align}
    &\Cov_\mu (f,g) =  \langle A_\rho^{-1} D (f-\mu(f)), \e^{-\rho \psi} D (g-\mu(g)) \rangle_{L^2(C_\mu^!)} \nonumber \\
    & \quad \leq \e^{-\rho \, \dist(\Lambda_f,\Lambda_g)} \langle  A_\rho^{-1} D (f-\mu(f)), D (g-\mu(g)) \rangle_{L^2(C_\mu^!)} \nonumber \\
    & \quad \leq \e^{-\rho \, \dist(\Lambda_f,\Lambda_g)} \norm{A_\rho^{-1}} \norm{Df}_{L^2(C_\mu^!)} \norm{Dg}_{L^2(C_\mu^!)}. \label{eq:thm_main_proof}
\end{align}

\subsection{Construction of the intertwiner} \label{sec:intertwiner}
A naive approach would be to use the operator $DD^\ast$ as $A$, where $D^\ast\colon L^2(C_\mu^!) \supset \dom(D^\ast) \to L^2(\mu)$ is the integration by parts adjoint of $D$.
Indeed, we can intuitively think of the generator $L$ as $D^\ast D$, and $DD^\ast$ trivially satisfies the intertwining relation, 
\begin{equation*}
    (DD^\ast)D = D(D^\ast D).
\end{equation*}

\noindent However, the operator $DD^\ast$ turns out to be a bad choice, since the multiplication with the weight $\e^{-\rho \psi}$ does not map the range of $D$ into itself.
To see this, first note that on a suitable dense subset $\D\subset L^2(C_\mu^!)$ (defined in Section \ref{sec:core}), the adjoint $D^\ast$ is given by
\begin{equation}
    \label{eq:Skorohod_def}
    D^\ast F (\eta) = \sum_{x\in\eta} F(x,\eta-\delta_x) - \int_{\R^d} z \e^{-H(x\mid\eta)} F(x,\eta) \dd x.
\end{equation}
It is an analog of the \emph{Kabanov-Skorohod integral} for Poisson point processes, see e.g.\ \cite{Last_Sto_Analy_PPP} and references therein.
Note that for $f\in \F$, $D_xf \in \dom(D)$ for all $x$, and $(x,y,\eta)\mapsto D_y D_x f(\eta)$ is symmetric in $x,y$.
But $D_x \e^{-\rho\psi(y)} D_y f(\eta) \neq D_y \e^{-\rho\psi(x)} D_x f(\eta)$ in general.
This means that $\e^{-\rho\psi} Df$ must have a non-trivial component in $\ker (\bar DD^\ast)$, and hence $\ker \bar DD^\ast \neq \{0\}$, in other words $0 \in \spec (DD^\ast)$.

We overcome this by observing that the intertwining relation only needs to hold on $\ran(D)$.
Hence, we want to construct an operator that agrees with $DD^\ast$ on $\ran(D)$.
Applying $DD^\ast$ to $Df$ where $f\in\dom(D)$, we get 
\begin{align*}
    DD^\ast (Df) (x,\eta) =& \sum_{y\in\eta} (D_xD_y f) (\eta-\delta_y) + D_x f(\eta) - \int (D_xD_y f) (\eta) z \e^{-H(y\mid \eta+\delta_x)} \dd y \\
    & -\int D_y f(\eta)(\e^{-v(x-y)}-1) z \e^{-H(y\mid \eta)} \dd y\\
\end{align*}
The fact that higher order finite differences are symmetric in the spatial arguments, in particular, the symmetry $D_xD_y f = D_yD_x f$ suggests that we consider the following operators,
\begin{align}
    A &= A_0 - K \label{eq:A_def}\\
    A_0 F (x,\eta) &= \sum_{y\in\eta} D_y F (x,\eta-\delta_y) + F(x,\eta) - \int D_y F(x,\eta) z \e^{-H(y\mid \eta+\delta_x)} \dd y \label{eq:A_0_def}\\
    K F(x,\eta) &= \int F(y,\eta)(\e^{-v(x-y)}-1) z \e^{-H(y\mid \eta)} \dd y \label{eq:K_def}
\end{align}
for $F\in L^2(C_\mu^!)$ such that the right-hand sides are all in $L^2(C_\mu^!)$.
By this construction, intertwining relation \eqref{eq:DL_AD} holds for $f \in \F$, provided that $D\F\subset \dom(A)$.
We prove the intertwining relation for $f\in \dom(D)$ with $Lf\in\dom(D)$, which covers the case of $f\in\F$, in Section \ref{sec:Cov_Id}.

\subsection{Coercivity identity and comparison with the Witten Laplacian} \label{sec:Coer_Id}
The construction of the operator $A$ described here can be seen as another derivation of the \emph{coercivity identity} by Kondratiev, Kuna and Ohlerich \cite[Corollary 3.2]{KKO}. 

A bilinear form $a$ on a Hilbert space $H$ is called coercive, if there exists a constant $c>0$ such that $a(x,x)\geq c\norm{x}^2$ for all $x\in H$, see e.g.\ Renardy and Rogers \cite{PDE_book}.
In our context, we consider the Dirichlet form $\langle D \cdot, D \cdot \rangle = \langle \cdot, \bar{L} \cdot \rangle$ (equality proven in Lemma \ref{lem:injectivity_L}) on $L^2(\mu)$.
Since $L1 = 0$, the generator has non-trivial kernel and the Dirichlet form is not coercive.
However, one can consider the orthogonal complement of the kernel, $\mathsf{Ker}(\bar L)^\perp=\mathsf{Ran}(\bar L)$, in which case the inequality becomes
\begin{equation}
    \label{eq:KKO_coer_ineq}
    \langle Lf, Lf \rangle_{L^2(\mu)} \geq c \langle f, Lf \rangle_{L^2(\mu)}.
\end{equation}
As shown by Kondratiev and Lytvynov by spectral method \cite{Kondratiev_Lytvynov_2005}, \eqref{eq:KKO_coer_ineq} is equivalent to the existence of a spectral gap of size $c$.
Hence, it is interesting to study the \emph{coercivity identity}, which are explicit formulation of $\langle Lf, Lf \rangle_{L^2(\mu)}$.

Kondratiev et al. \cite{KKO} derived a version of the coercivity identity and used it to give a sufficient condition of the existence of a spectral gap.
With the intertwining relation \eqref{eq:DL_AD} (cf.\ Lemma \ref{lem:A_L_intertwine}), we have
\begin{equation*}
    \langle Lf, Lf \rangle_{L^2(\mu)} = \langle Df, D Lf \rangle_{L^2(C_\mu^!)} = \langle Df, A Df \rangle_{L^2(C_\mu^!)},
\end{equation*}
for all $f \in \dom(D)$ such that $Lf \in \dom (D)$.
This recovers the coercivity identity of Kondratiev et al.\ \cite{KKO} by inserting \eqref{eq:A_def}-\eqref{eq:K_def}.
Furthermore, we can interpret the condition of Kondratiev et al.\ \cite[Theorem 3.4]{KKO} as the supremum of spectrum of $K$ is bounded from above away from $1$: there exists a constant $c\in(0,1]$ such that
\begin{equation}
    \label{eq:KKO_condition}
    \sup \spec (K) = \sup_{\substack{F\in L^2(C_\mu^!)\\ \norm{F}_2=1}} \langle F, K F \rangle \leq 1-c.
\end{equation}
The constant $\lambda_{\mathrm{spec}}^{-1}$ from \eqref{eq:lambda_spec_def} provides a natural bound: $\sup \spec (K) \leq z \lambda_{\mathrm{spec}}^{-1}$.
    
To formulate in a way closer to the Witten Laplacian by Helffer and Sj\"ostrand, we can define
a ``diagonal generator'' $L_{\text{diag}}$ on $L^2(C_\mu^!)$ which treats a function on $\R^d\times\NN$ as a function on $\NN$ instead and is the same as $L$ with a point frozen at $x$.
This leads to
\begin{align}
    L_{\text{diag}} F (x,\eta)  & \coloneqq (L_x F (x,\cdot))(\eta) \nonumber \\
    & \coloneqq \sum_{y\in\eta} (F(x,\eta) - F (x,\eta-\delta_y)) - \int (F(x,\eta+\delta_y) - F(x,\eta)) z \e^{-H(y\mid \eta+\delta_x)} \dd y, \label{eq:L_x_def} \\
    A &= L_{\text{diag}} +1-K.    \label{eq:A_L_diag}
\end{align}
The operator $L_{\text{diag}}$ is positive semi-definite and (essentially) self-adjoint. 
By bounding the supremum of spectrum of $K$ away from $1$, i.e.\ \eqref{eq:KKO_condition}, we have $\mathsf{dist}(0,\mathsf{spec}(A))>0$ as desired.
Furthermore, since $L_{\text{diag}}$ ``acts diagonally'', it is reasonable to think that it might commute with multiplication operator, yielding $A_\rho = A_0 - K_\rho$ with 
\begin{equation}
    \label{eq:K_rho_def}
    K_\rho = \e^{\rho \psi} K \e^{-\rho \psi},
\end{equation}
for which the spectrum can be controlled in a similar fashion to that of $K$.
We carefully examine all these in the rest of this article.

\begin{rem}
    The notion of ``diagonal action'' is defined rigorously in the theory of \emph{measurable fields} as a decomposable operator, see e.g.\ the book of Dixmier \cite{Dixmier}.
    Here, we have that $\Ldiag$ is a decomposable operator on $L^2(C_\mu^!) = \int^{\oplus}_{\R^d} L^2(\NN,z\,\e^{-H(x\mid\cdot) \mu}) \dd x$, with the fiber operator $L_x$, i.e.\ $\Ldiag = \int^\oplus L_x \dd x$.
    In fact, this formalism also brings us closer to the (unitarily transformed) Witten Laplacian of Helffer and Sj\"ostrand (see e.g.\ \cite{helffer}),
    \begin{equation*}
        A_\Phi^{(1)} = A_\Phi^{(0)} \otimes \1 + \Hess \Phi,
    \end{equation*}
    where $\Phi$ is a suitable Hamiltonian.
    With a counting measure $\tilde \delta$ and a Gibbs measure $\nu$ on a lattice $\Gamma \subset \Z^d$, we can rewrite the term $A_\Phi^{(0)} \otimes \1$ as a decomposable operator on $\int^\oplus_{\Gamma} L^2(\R^{\Gamma},\nu) \tilde \delta(\dd x) = \bigoplus_{x\in\Gamma} L^2(\R^{\Gamma},\nu)$ with fiber operator $A_\Phi^{(0)}$.
    To be more precise, this requires an identification of vector-valued functions with scalar-valued functions as follows: the vector-valued functions (the one-forms) $F \colon \R^\Gamma\to\R^\Gamma$ with components $(F_i)_{i\in\Gamma}$ is identified with a real-valued function $\tilde F\colon \R^\Gamma\times \Gamma \to \R$, with $\tilde F(X,i) = F_i(X)$ for all $(X,i)\in \R^\Gamma\times\Gamma$.
    Under this identification, the term $\Hess \Phi$ is similar to the operator $K$ defined in \eqref{eq:K_def} in that it is an integral operator that leaves the configuration space component untouched,
    \begin{equation*}
        [(\Hess \Phi )\tilde F](X,i) = \sum_{j\in\Gamma} (\Hess \Phi)_{i,j} \tilde F (X,j). 
    \end{equation*}
\end{rem}

\begin{rem}
    The equation \eqref{eq:A_L_diag} suggests a Weizenb\"ock-type formula, with $\Ldiag$ and $A$ playing the role of the Bochner Laplacian respectively the Hodge Laplacian on one-forms.
    We study this in a forthcoming paper.
\end{rem}

\section{Cores of operators} \label{sec:core}
It is more convenient to work with explicit domains.
We study the various cores for the operators introduced in Section \ref{sec:operators}.
In Section \ref{sec:F_FCb}, we compare the two classes of test functions in $L^2(\mu)$, $\F$ and $\mathscr{FC}_b$.
The goal is to conclude that $(L_x, \F)$ is essentially self-adjoint if $(L_x,\mathscr{FC}_b)$ is, where both operators are given by \eqref{eq:L_x_def}.
This is the content of Lemma \ref{lem:core_switching} and it allows us to reduce the analysis to examining if Kondratiev and Lytvynov's result \cite{Kondratiev_Lytvynov_2005} applies to the latter.
In Section \ref{sec:A_core}, we introduce a dense subset of $L^2(C_\mu^!)$ which is our candidate of core for both $A$ and $D^\ast$.
For $z\in\C$, let us denote $z^\ast$ the complex conjugate, and for functions $f\in L^2(\mu)$, let us denote the centered verion as $\bar{f} = f - \mu(f)$.

\subsection{Comparing \texorpdfstring{$\F$}{F} and \texorpdfstring{$\mathscr{FC}_b$}{FCb} as core of \texorpdfstring{$L_x$}{Lx}} \label{sec:F_FCb}
In finite volume, Wu proved directly that both are core of the same generator \cite[Proposition 3.1]{LMWu}.
However, since it is more difficult to prove such statement directly in infinite volume, we prove that $\F$ is a core if $\mathscr{FC}_b$ is in Lemma \ref{lem:core_switching}.
We then check that $\mathscr{FC}_b$ is indeed a core later in Section \ref{sec:ESA}.

Since $L_x$ and $\Ldiag$ are derived from the operator $A$ on $L^2(C_\mu^!)$, it is more appropriate to treat $L_x$ as an operator on $L^2(\NN,\mu_x)$, where 
\begin{equation*}
    \mu_x=z\e^{-H(x\mid\cdot)}\mu.
\end{equation*}
Note that since we have nonnegative potential, the Papangelou intensity is bounded, $z\e^{-H(x\mid\cdot)}\leq 1$, hence $L^2(\mu) \subset L^2(\mu_x)$ for all $x\in\R^d$.

We first recall that the measure $\mu_x$ satisfies a GNZ-type equation, which is well-known in the mathematical physics community, see e.g.\ Michelen and Perkins \cite{MichelenPerkins}.
We include it here for completeness.
\begin{lem}
    \label{lem:gen_GNZ}
    The measure $\mu_x$ satisfies the generalised GNZ equation: for all measurable $F\colon \R^d\times \NN \to \R_+\cup\{\infty\}$,
    \begin{equation}
        \label{eq:gen_GNZ}
        \E_{\mu_x}\Bigl[ \int_{\R^d} F(y,\Phi) \Phi(\dd y) \Bigr] = \int_{\R^d} \E_{\mu_x}\Bigl[ z\, \e^{ - \beta H(y \mid\Phi+\delta_x)} F(y,\Phi+\delta_y)\Bigr] \dd y.
    \end{equation}
\end{lem}

\begin{proof}
    This follows from the standard GNZ equation for $\mu$ and the decomposition of energy,
    \begin{equation*}
        H(y\mid \eta + \delta_x) = H(y\mid\eta) + v(y-x).
    \end{equation*}

    \begin{align*}
        &\E_{\mu_x}\Bigl[ \int_{\R^d} F(y,\Phi) \Phi(\dd y) \Bigr] = \int_{\NN} \int_{\R^d} F(y,\eta) \eta(\dd y) z \, \e^{-H(x\mid\eta)} \mu(\dd \eta) \\
        & \quad = \int_{\R^d} \int_{\NN} z\, \e^{-H(y\mid\eta)} F(y,\eta+\delta_y) z \, \e^{-H(x\mid\eta+\delta_y)} \mu(\dd \eta) \dd y \\
        & \quad = \int_{\R^d} \int_{\NN} z\, \e^{-H(y\mid\eta+\delta_x)} F(y,\eta+\delta_y) z \, \e^{-H(x\mid\eta)} \mu(\dd \eta) \dd y \\
        & \quad = \int_{\R^d} \E_{\mu_x}\Bigl[ z\, \e^{ - \beta H(y \mid\Phi+\delta_x)} F(y,\Phi+\delta_y)\Bigr] \dd y. \qedhere
    \end{align*}
\end{proof}

As expected, the multivariate GNZ-type equation follows from iteration of \eqref{eq:gen_GNZ}, and this gives us the Ruelle bound for $\mu_x$ as well.
\begin{coro}
    \label{coro:gen_MGNZ_Ruelle_bound}
    The measure $\mu_x$ satisfies the multivariate GNZ-type equation: for all measurable $F\colon (\R^d)^n \times \NN \to \R_+\cup\{\infty\}$,
    \begin{align}
        \label{eq:gen_MGNZ}
        &\E_{\mu_x} \Bigl[ \int_{(\R^d)^n} F(x_1,\dots,x_n;\Phi) \Phi^{(n)} (\dd (x_1,\dots,x_n)) \Bigr] \nonumber \\
        & \quad = \int_{(\R^d)^n} \E_{\mu_x} \Bigl[ F(x_1,\dots,x_n;\Phi+\delta_{x_1}+\dots+\delta_{x_n})\,z^n\,\e^{-H(\delta_{x_1}+\dots+\delta_{x_n}\mid\Phi+\delta_x)} \Bigr] \dd x_1 \cdots \dd x_n,
    \end{align}
    where $\Phi^{(n)}$ is the $n$-factorial measure of $\Phi$, and $H(\eta\mid\theta) \coloneqq H(\eta+\theta)-H(\theta)$.
    Furthermore, the correlation functions $\rho^{(x)}$ corresponding to $\mu_x$ satisfy
    \begin{equation}
        \rho_{n}^{(x)} (x_1,\dots,x_n) = z^n \int_{\NN} \e^{-H(\delta_{x_1}+\cdots+\delta_{x_n}\mid \Phi + \delta_x)} \,z\,\e^{-H(x\mid\Phi)} \mu(\dd \Phi) = \rho_{n+1}(x,x_1,\dots,x_n),
    \end{equation}
    where $\rho_n$ is the $n$-point correlation functions corresponding to $\mu$.
    Furthermore, the Ruelle bound holds if it holds for $\mu$.
\end{coro}

We now turn to the domains $\F$ and $\mathscr{FC}_b$.
Before proving the main goal of this section, Lemma \ref{lem:core_switching}, we show that $L_x$ is symmetric on $\F$.
\begin{lem}
    \label{lem:L_x_symm_F}
    The operator $(L_x, \F)$ is symmetric and positive semidefinite on $L^2(\mu_x)$.
\end{lem}

\begin{proof}
    It is straightforward to see that for $f\in\F, |L_x f(\eta)| \leq 2 \norm{f}_\infty (z|\Lambda_f| + N_{\Lambda_f}(\eta))$, where $\Lambda_f$ is the region of dependence of $f$, see Section \ref{sec:results}.
    Combined with Ruelle's bound it follows that for all $x\in\R^d$, $L_x h \in L^2(\mu)$.
    The rest follows from straightforward computation and the GNZ-type equation \eqref{eq:gen_GNZ} for $\mu_x$.
    Let $f,g\in\F$ be nonnegative,
    \begin{align*}
        &\langle f, L_x g \rangle_{L^2(\mu_x)} = \int f(\eta) \Bigl(\sum_{y\in\eta} D_y g (\eta-\delta_y) - \int D_y g(\eta) z \e^{-H(y\mid \eta+\delta_x)} \dd y \Bigr) z \e^{-H(x\mid \eta)}\mu (\dd \eta) \\
        & \quad = \int \int \Bigl(f(\eta+\delta_y)D_y g(\eta) - f(\eta)D_y g(\eta) \Bigr) z \e^{-H(y\mid \eta+\delta_x)} z \e^{-H(x\mid \eta)} \dd y \mu (\dd \eta) \\
        & \quad = \int \int D_yf(\eta)D_y g(\eta) z \e^{-H(y\mid \eta+\delta_x)} z \e^{-H(x\mid \eta)} \dd y \mu (\dd \eta).
    \end{align*}
    The statement follows by reversing the calculation and the roles of $f,g$.

    For general $f,g\in\F$, since they are bounded and local, Ruelle's bound enables the dominated convergence theorem and thus the same statement holds.
\end{proof}

\begin{lem}
    \label{lem:core_switching}=
    For all $x\in\R^d$, $(L_x, \F)$ is essentially self-adjoint if $(L_x,\mathscr{FC}_b)$ is.
\end{lem}

\begin{proof}
    The two operators are treated as restrictions of the $(L_x,\F \cup \mathscr{FC}_b)$ given by \eqref{eq:L_x_def}.
    We show that, with respect to the graph norm $\norm{\cdot}_{g,L_x} = \norm{\cdot}_{L^2(\mu_x)} + \norm{L_x \cdot}_{L^2(\mu_x)}$, the closure of $\mathscr{FC}_b$ is in the closure of $\F$, and conclude by maximality of the unique self-adjoint extension.

    Consider 
    \begin{equation*}
        h = g\bigl(\langle f_1, \cdot\rangle, \dots,\langle f_m, \cdot\rangle \bigr) \in \mathscr{FC}_b, 
    \end{equation*}
    where $m\in\N, g\in\mathscr{C}_b^\infty(\R^m)$ and $f_1,\dots,f_n\in \mathscr{C}_0(\R^d)$.
    Without loss of generality we assume that $f_1,\dots,f_m\geq0$, otherwise we decompose the functions and consider the negative part separately.
    For each $i\in\{1,\dots,m\}$, let $(f_{i,n})_{n\in\N}$ be a sequence of simple functions such that $f_{i,n} \to f_i$ uniformly as $n\to\infty$ and supported on $\Lambda_{f_i}$.
    As an example we may take the staircase approximation.
    Furthermore, assume that $f_{i,n} = \sum_{\ell=1}^{n} c_{i,n}(\ell) \1_{B_{i,n,\ell}}$ for $c_{i,n}\geq 0$ and $B_{i,n,\ell}\subset \R^d$ bounded Borel. 
    Then we have
    \begin{equation*}
        \langle f_{i,n}, \eta \rangle = \Bigl\langle \sum_{\ell=1}^{n} c_{i,n}(\ell) \1_{B_{i,n,\ell}} , \eta \Bigr\rangle = \sum_{\ell=1}^{n} c_{i,n}(\ell) N_{B_{i,n,\ell}}(\eta).
    \end{equation*}
    Hence, there exists function $g_n \colon \N_0^{mn} \to \R$ such that
    \begin{equation*}
        g_n\bigl(N_{B_{1,n,1}}(\cdot),\dots,N_{B_{1,n,n}}(\cdot),N_{B_{2,n,1}}(\cdot),\dots,N_{B_{m,n,n}}(\cdot)\bigr) = g\bigl(\langle f_{1,n}, \cdot\rangle, \dots,\langle f_{m,n}, \cdot\rangle \bigr),
    \end{equation*}
    and we have 
    \begin{equation*}
        h_n = g\bigl(\langle f_{1,n}, \cdot\rangle, \dots,\langle f_{m,n}, \cdot\rangle \bigr) \in \F \text{ for all }n\in \N.
    \end{equation*}

    For any $\eta\in\NN$, we have
    \begin{align*}
        &\abs{\langle f_{i,n}-f_i,\eta \rangle} \leq \int_{\Lambda_{f_i}} \abs{f_{i,n}-f_i} \eta(\dd x) \\
        &\quad \leq \eta(\Lambda_{f_i}) \sup_{x\in\Lambda_{f_i}} \abs{f_{i,n}-f_i} \to 0, \quad \text{as } n\to\infty,
    \end{align*}
    hence $\langle f_{i,n},\eta \rangle \to \langle f_i,\eta \rangle$ as $n\to\infty$.
    Together with continuity of $g$, we have the pointwise limit $\lim_{n\to\infty}h_n(\eta) = h(\eta)$ for all $\eta \in \NN$.
    From this $\overline{\mathscr{FC}_b}^{\norm{\cdot}_{L^2(\mu_x)}} \subset \overline{\F}^{\norm{\cdot}_{L^2(\mu_x)}}$ easily follows.
    
    We now show that $\norm{L_x (h_n-h)}_{L^2(\mu_x)}\to 0$.
    Let $\Lambda_h=\cup_{i=1}^m \Lambda_{f_i}$, one has
    \begin{align*}
        &\norm{L_x (h_n-h)}_{L^2(\mu_x)} \\
        & \quad \leq 2 \int \Bigl\lvert \int_{\Lambda_h} z\,\e^{-H(y\mid\eta+\delta_x)} \bigl( h_n(\eta+\delta_y) - h(\eta+\delta_y) + h(\eta) - h_n(\eta) \bigr) \dd x \Bigr\rvert^2 \,z\,\e^{-H(x\mid\eta)} \mu(\dd \eta) \\
        & \qquad + 2 \int \Bigl\lvert \int_{\Lambda_h} \bigl( h_n(\eta-\delta_y) - h(\eta-\delta_y) + h(\eta) - h_n(\eta) \bigr) \eta(\dd y) \Bigr\rvert^2 \,z\,\e^{-H(x\mid\eta)} \mu(\dd \eta).
    \end{align*}
    For the birth terms we bound
    \begin{align*}
        &\Bigl\lvert \int_{\Lambda_h} z \e^{-H(y\mid\eta+\delta_x)} \bigl(D_y h_n(\eta) - D_y h(\eta)\bigr) \dd y\Bigr\rvert \\
        & \quad \leq z \int_{\Lambda_h} \Bigl( \abs{h_n(\eta) - h(\eta)} + \abs{h_n(\eta+\delta_y) - h(\eta+\delta_y)} \Bigr) \dd y \to 0
    \end{align*}
    by domninated convergence theorem.
    For the death terms, we bound
    \begin{align*}
        &\int_{\Lambda_h} \Bigl( \abs{h_n(\eta-\delta_y) - h(\eta-\delta_y)} + \abs{ h(\eta) - h_n(\eta)} \Bigr) \eta(\dd y) \\
        & \quad \leq \eta(\Lambda_h) \Bigl( \sup_{x\in \eta\cap\Lambda_h} \abs{h_n(\eta-\delta_y) - h(\eta-\delta_y)} + \abs{ h(\eta) - h_n(\eta)} \Bigr),
    \end{align*}
    where $y\in \eta\cap\Lambda_h$ means $y\in\Lambda_h$ such that $\eta(\{y\}) = 1$. 
    The second term in the bracket converges to zero without problem.
    The first term with the supremum suggests that we might need uniform convergence of $(h_n)_n$.
    However, since the supremum runs over a finite set ---as $\eta(\Lambda_h)<\infty$ --- it is actually a maximum over a finite set and hence converges to zero as well.
    Indeed, if it does not converge to zero, it means for some $y$ in the finite set $\eta \cap \Lambda_h$, $h_n(\eta-\delta_y)$ does not converge to $h(\eta-\delta_y)$, contradicting the pointwise convergence we obtained above.
    The convergence $\norm{L_x (h_n-h)}_{L^2(\mu_x)}\to 0$ now follows from application of dominated convergence theorem.

    Let $(T_1,\mathscr{FC}_b) = (L_x,\mathscr{FC}_b)$ be essentially self-adjoint and denote $\bar T_1$ its closure.
    Let $(T_2,\F) = (L_x,\F)$ and $\bar T_2$ be its closure.
    By the argument above, we have that $\bar T_2$ is an extension of $\bar T_1$ and $\bar T_2$ is symmetric by Lemma \ref{lem:L_x_symm_F}, thus
    \begin{equation*}
        \bar T_1 \subset \bar T_2 \subset \bar T_2^\ast \subset \bar T_1^\ast = \bar T_1.
    \end{equation*}
    Hence they coincide and $\bar T_2$ is self-adjoint.
\end{proof}

\subsection{Candidate core for \texorpdfstring{$A$}{A}} \label{sec:A_core}
We introduce now a countable subset $\Fcount$ of $L^2(\mu_x)$ and build on it a candidate core $\D$ for the operator $A$.
The sets are defined as
\begin{align}
    &\Fcount := \Bigl\{\, g\bigl(N_{B_1},\dots,N_{B_k}\bigr) \colon k\in\N,\
    B_i \text{ finite unions of rational boxes},& \nonumber \\
    & \hphantom{\Fcount := \{\, g\bigl(N_{B_1},\dots,N_{B_k}\bigr) \colon k\in\N, \} } g\colon\N_0^k\to\Q \text{ finitely supported} \Bigr\},& \\
    &\D := \Span\bigl\{\, f\otimes h \colon f\in L^\infty_c(\R^d),\ h\in\Fcount \,\bigr\},
    \quad \text{with } (f\otimes h)(\eta,w) := f(w)\,h(\eta).
\end{align}
Here, the $\Span$ is over $\C$ and $L^\infty_c(\R^d)$ is the space of compactly supported, bounded, complex-valued functions. 
Having a core spanned by a countable set will allow us to pass essential self-adjointness from $L_x$ to $A$, as we will see in Section \ref{sec:ESA}.
The span over $\C$ instead of $\R$ also means that we are treating the $L^2$ spaces as Hilbert spaces over $\C$, which is more common in functional analysis and is needed when we apply the standard criteria for essential self-adjointness for operators on Hilbert spaces, cf.\ Proposition \ref{prop:A_0_ESA}.
However, since our operators of interest commute with multiplication with the imaginary unit $i$, this does not cause any problem and we can proceed as usual.

The idea of a core (as dense subset of $L^2(\mu_x)$) spanned by a countable set comes from the measurable field theory.
In the language of measurable field theory, $L^2(C_\mu^!) = \int^\oplus L^2(\mu_x) \dd x$ is a measurable field and $\Fcount$ is a \emph{fundamental sequence} in the sense of Dixmier \cite{Dixmier}.
The set $\D$ is also obtained via a standard way to construct a dense subset of the measurable field \cite[Part II, Chapter 1, Proposition 7]{Dixmier}.
The countability allows us to handle measurability when reducing the analysis of $A$ as an operator on $L^2(C_\mu^!)$ to that of $L_x$ as an operator $L^2(\mu_x)$.
For the convenience of the readers, we proceed without the measurable field theory and use only standard notations from functional analysis and measure theory.

We first check that $\Span \Fcount$ can be used as a core for $L_x$.
\begin{lemma}
    \label{lem:countable_core}
    For any $x\in\R^d$, $\Span \Fcount$ is dense in $\F$ in the graph norm of $L_x$.
\end{lemma}

\begin{proof}
    Let $\F \ni h = g (N_{B_1},\dots,N_{B_m})$ where $B_1,\dots,B_m$ are finite unions of rational boxes.
    By the staircase approximation of $g$ we get a sequence of functions $g_n\colon \N_0^m \to \Q$ such that $g_n \to g$ pointwise.
    The convergence in graph norm follows from an analogous argument of the proof of Lemma \ref{lem:core_switching}.

    For general bounded $B_i$'s, by outer regularity of Lebesgue measure, for any $\epsilon>0$ we can find countable union of pairwise disjoint open boxes $\cup_j R_{j,i}$ such that $\abs{\cup_j R_{j,i} \Delta B_i} < \epsilon$.
    Since $B_i$ is bounded, we can choose $J\in\N$ such that  $\sum_{j>J} |R_{j,i}|<\epsilon$.
    For each $R_{j,i}$ with $j\leq J$, we can find a rational box $R_{j,i}^\prime \supset R_{j,i} $ such that $|R_{j,i}^\prime|-|R_{j,i}|<\epsilon/J$.
    Hence, for all $\epsilon>0$, there exists a finite union of rational boxes $U=\cup_{j\leq J}R_{j,i}^\prime$ such that $|U\Delta B_i|<3\epsilon$.
    \noindent Let $\epsilon_n<2^{-n}$ and $B_{i,n}$ be a finite union of rational boxes such that $|B_{i,n} \Delta B_i|\leq 3 \epsilon_n$.
    Consequently, we have $\sum_n \abs{B_{i,n} \Delta B_i} < \infty$.
    Let $h_n = g(N_{B_{1,n},\dots})$.
    By Borel-Cantelli for $L_x$, for $L_x$-a.a.\ $\eta$ there exists $\bar n (\eta) \in \N$ such that $N_{B_{i,n}}(\eta) = N_{B_i}(\eta)$ for $n > \bar n(\eta)$.
    In this situation, we also have $L_x h_n (\eta) = L_x h (\eta)$.
    Note that $|L_x h(\eta)| \leq 2 \norm{h}_\infty (z|\Lambda_h| + N_{\Lambda_h}(\eta))$. 
    By dominated convergence theorem and the Ruelle bound, we conclude that $\norm{L_x h_n - L_x h} \to 0$ and the lemma follows.
\end{proof}

The following lemma is a standard result in measurable field theory.
We present here a proof adapted to our setting and does not use the language of measurable field theory.
\begin{lemma}
    \label{lem:D_dense}
    The set $\D$ is dense in $L^2(C_\mu^!)$.
\end{lemma}

\begin{proof}
    Let $L^2(C_\mu^!) \ni F \perp \D$.
    This means that for any $f\in L^\infty_c(\R^d)$ and $h \in \Fcount$,
    \begin{equation*}
        \int_{\R^d} \int_\NN (F(x,\eta))^\ast f(x) h (\eta) z\,\e^{-H(x\mid \eta)} \mu(\dd \eta) \dd x = 0,
    \end{equation*}
    where $(F(x,\eta))^\ast$ is the complex conjugate of $F(x,\eta)$.
    Since $f$ is arbitrary, this means for every $h\in\Fcount$, there exists a $\mathsf{Leb}$-null set $\mathcal{N}_h$ such that for $x\notin \mathcal{N}_h$,
    \begin{equation}
        \label{eq:perp_Fcount}
        \langle F(x,\cdot),h \rangle_{L^2(\mu_x)} = \int_\NN (F(x,\eta))^\ast h(\eta) z\,\e^{-H(x\mid\eta)} \mu(\dd \eta) =0.
    \end{equation}
    Since $\Fcount$ is countable, \eqref{eq:perp_Fcount} is true for any $h\in\Fcount$ and $x\notin \mathcal{N} = \cup_{h\in\Fcount} \mathcal{N}_h$.
    Testing against $h(\eta) = \1_{N_{B}(\eta)<M}$ for any $M\in \N$, where $B$ is an arbitrary bounded Borel set, reveals that $\int_A F(x,\eta) \e^{-H(x\mid\eta)}\mu(\dd\eta)=0$ for $x\notin \mathcal{N}$ and measurable $A\in\NN$.
    Hence $F=0$ $C_\mu^!$-almost surely and $\D$ is dense in $L^2(C_\mu^!)$.
\end{proof}

\section{Essential self-adjointness and spectral bound} \label{sec:ESA}
In this section we prove essential self-adjointness of the operator $(A,\D)$ and show a bound on its spectrum, cf.\ Proposition \ref{prop:A_ESA_Spec_Gap}.
More precisely, we show that the numerical range of $A$ is bounded, and apply a theorem of Kato \cite[Chapter V, Theorem 3.2]{Kato} to show that the operator $A$ has bounded inverse.
The essential self-adjointness and the existence of the bounded inverse are used later in Section \ref{sec:Cov_Id} to prove the covariance identity.
We include a short argument showing that $\lambda_\mathrm{spec} >0$, cf.\ Lemma \ref{lem:lambda_positive}.

For the essential self-adjointness, we first show that the operator $(L_x,\Span\Fcount)$ is essentially self-adjoint.
Then, we use the ``diagonality'' of $\Ldiag$ to pass this property to $(A_0,\D)$ and finally to $(A,\D)$ via the Kato-Rellich theorem.
We recall that the Kato-Rellich theorem states that self-adjointness of operators is stable under (relatively) bounded perturbation.
We remind the readers that we denote $z^\ast$ the complex conjugate of the complex value $z\in \C$, while for an operator $T$, $T^\ast$ denotes its adjoint.

\begin{prop}
    \label{prop:L_x_ESA}
    The operator $(L_x,\mathscr{FC}_b)$ on $L^2(\mu_x)$ is essentially self-adjoint.
    Furthermore, $(L_x,\Span\Fcount)$ is essentially self-adjoint.
\end{prop}

\begin{proof}
    The proof of Kondratiev and Lytvynov \cite[Theorem 4.1]{Kondratiev_Lytvynov_2005} applies with minor modifications.
    We mention here the modifications without repeating the proof.
    
    The change from the operator $L$ on $L^2(\mu)$ to $L_x$ on $L^2(\mu_x)$ introduces additional factors $z\,\e^{-H(x\mid\cdot)}$ and $\e^{-v(x-\cdot)}$ in various places.
    More specifically, in their Lemmas 4.1 and 4.2, the approximation is now done with respect to the graph norm $\norm{\cdot}_{g,L_x}$.
    In their Lemmas 4.2 and 4.3, we replace $m_{I,i}(\dd x_i) = z \dd x_i$ by $m_{I,i}(\dd x_i) = z e^{-v(x-x_i)}\dd x_i$, and include in their (4.11) an additional factor of $z \e^{-H(x\mid\cdot)}$ coming from the norm $\norm{\cdot}_{L^2(\mu_x)}$.
    All these extra factors are nonnegative and bounded by one, and thus does not affect the approximations and bounds.

    It remains to show that the set of all continuous polynomials $\mathscr P$ is dense in $L^2(\mu_x)$.
    Let $f \in L^2(\mu_x),\, f \perp_{L^2(\mu_x)} \mathscr P$.
    This implies that $f \e^{-H(x\mid\cdot)} \perp_{L^2(\mu)} \mathscr P$, and by density of $\mathscr P$ in $L^2(\mu)$, $f \e^{-H(x\mid\cdot)} = 0$ $\mu$-almost surely, which is equivalent to $f=0$ $\mu_x$-almost surely.

    The essential self-adjointness of $(L_x,\Span\Fcount)$ follows Lemmas \ref{lem:core_switching} and \ref{lem:countable_core}.
\end{proof}

\begin{prop}
    \label{prop:A_0_ESA}
    The operator $(A_0,\D)$ is essentially self-adjoint.
\end{prop}

\begin{proof}
    We apply the standard criteria for essential self-adjointness: showing that $(A_0,\D)$ is densely defined, and  $\mathsf{Ran}(A_0 \pm i)$ are dense in $L^2(C_\mu^!)$, see e.g.\ Reed and Simon \cite[Theorem VIII.3]{ReedSimonI}.
    Recall that $A_0 = \Ldiag + 1$.
    Since $\Ldiag$ is ``diagonal'', we have $(A_0 f\otimes h) (x,\eta) = f(x) \bigl(L_x h(\eta) + h(\eta)\bigr)$, where $f\in L_c^\infty(\R^d), h \in \Fcount$.
    By linearity, Ruelle's bound and $|L_x h(\eta)| \leq 2 \norm{h}_\infty (z|\Lambda_h| + N_{\Lambda_h}(\eta))$, it follows that $A_0 \D \subset L^2(C_\mu^!)$.
    By Lemma \ref{lem:D_dense}, the operator $A_0$ is densely defined.   
    It is straightforward to see that $\Ldiag$ and thus also $A_0$ inherits the symmetry from $L_x$ (cf.\ Lemma \ref{lem:L_x_symm_F}).
    
    It remains to show that $\mathsf{Ran}(A_0 \pm i)$ are dense in $L^2(C_\mu^!)$.
    Let $F \in L^2(C_\mu^!)$, and assume for all $f \in L^\infty_c(\R^d), h \in \Fcount$,
    \begin{align*}
        0 & = \langle F, (A_0+i) f \otimes h \rangle_{L^2(C_\mu^!)} \\
        & = \int_{\R^d} \int_\NN F(x,\eta)^\ast f(x) (L_x + 1 + i) h(\eta) \,z\, \e^{-H(x\mid\eta)} \mu(\dd \eta) \dd x \\
        & = \int_{\R^d} f(x) \langle F(x,\cdot), (L_x+1+i) h \rangle_{L^2(\mu_x)} \dd x.
    \end{align*}
    Since $f \in L^\infty_c(\R^d)$ is arbitrary, we conclude that there exists a $\mathsf{Leb}$-null set $\mathcal{N}_h$ such that $ \langle F(x,\cdot), (L_x+1+i) h \rangle_{L^2(\mu_x)}=0$ for $x\notin \mathcal{N}_h$.
    Again by countability of $\Fcount$, we can find a $\mathsf{Leb}$-null set $\mathcal{N}$ such that for all $x\notin\mathcal{N}$ and $h\in\Fcount$, we have $ \langle F(x,\cdot), (L_x+1+i) h \rangle_{L^2(\mu_x)}=0$.
    Hence, for $\mathsf{Leb}$-almost every $x\in\R^d$, $F(x,\cdot) \perp_{L^2(\mu_x)} (L_x+1+i) \Span \Fcount = \ran(L_x\vert_{\Span \Fcount} +1 +i)$.
    By Proposition \ref{prop:L_x_ESA}, $(L_x + 1,\Span\Fcount)$ is essentially self adjoint ($1$ is a bounded operator and we can apply the Kato-Rellich theorem \cite[Theorem X.12]{ReedSimonII}), hence $\ran(L_x\vert_{\Span \Fcount} +1 +i)$ is dense in $L^2(\mu_x)$.
    Therefore $F(x,\cdot) = 0$ $\mu_x$-almost surely for $\mathsf{Leb}$-almost every $x$, or equivalently, $F=0$ $C_\mu^!$-almost surely.
    With this we deduce that $\mathsf{Ran}(A_0 + i)$ is dense in $L^2(C_\mu^!)$, and the same argument works for $\mathsf{Ran}(A_0 - i)$ as well.
\end{proof}

We now turn to the bound on the supremum of the spectrum of $K_\rho$.
Recall the definition of $K_\rho$, for a given bounded measurable set $\Lambda\subset \R^d$ and $R>0$,
\begin{equation}
    \label{eq:K_rho_def_new}
    K_\rho = \e^{\rho \psi} K \e^{-\rho \psi}, \quad \psi =\min \{\mathsf{dist}(\cdot,\Lambda),R\}.
\end{equation}
We first show that $K_\rho$ are bounded operators for $\rho\geq 0$ with $C_\rho<\infty$.

\begin{lemma}
    \label{lem:K_rho_bound}
    Let $\Lambda\subset \R^d$ be a bounded measurable set, and $\psi=\min \{\mathsf{dist}(\cdot,\Lambda),R\}$ the Euclidean distance $\dist$ on $\R^d$ and some $R>0$.
    Then, for $\rho\geq 0$ with $C_\rho<\infty$, the operator $K_\rho = \e^{\rho \psi} K \e^{-\rho \psi}$ is bounded,
    \begin{equation}
        \norm{K_\rho} \leq zC_\rho.
    \end{equation}  
\end{lemma}

\begin{proof}
    By the reverse triangle inequality, we have $\psi(x) - \psi(y) \leq |x-y|$.
    By Cauchy-Schwarz,
    \begin{align*}
        &\norm{K_\rho G}_{L^2(C_\mu^!)}^2 = \int_{\R^d} \int_\NN |K_\rho G (x,\eta)|^2 z\,\e^{-H(x\mid\eta)} \mu(\dd \eta) \dd x \\
        & \quad \leq \int_{\R^d} \int_\NN  z\, \e^{-H(x\mid\eta)} \Bigl( \int_{\R^d} z\, \e^{-H(y\mid\eta)} \e^{\rho(\psi(x)-\psi(y))} |\e^{-v(x-y)}-1| \, |G(y,\eta)|^2 \dd y \, \times \\
        & \qquad \int_{\R^d}  z\, \e^{-H(y\mid\eta)} \e^{\rho(\psi(x)-\psi(y))}| \e^{-v(x-y)}-1| \dd y \Bigr) \mu(\dd\eta) \dd x \\
        & \quad \leq z C_\rho \int_\NN \int_{\R^d}  z\, \e^{-H(y\mid\eta)} |G(y,\eta)|^2 \int_{\R^d}  z\, \e^{-H(y\mid\eta)}  \e^{\rho(\psi(x)-\psi(y))} |\e^{-v(x-y)}-1| \dd x \dd y \mu(\dd \eta)\\
        & \quad \leq (z C_\rho)^2 \norm{G}_{L^2(C_\mu^!)},
    \end{align*}
    where we have used the Tonelli theorem in the second inequality.
\end{proof}

The same argument shows that $\lambda_{\mathrm{spec}}^{-1} \leq C_0$.
To see this, consider an auxiliary operator $T$ on $L^2(\dd x)$, which is defined as the integral operator with the integral kernel $(\e^{-v(x-y)}-1)$.
Then, by the same argument as above,
\begin{equation*}
    \lambda_{\mathrm{spec}}^{-1} = \sup\spec(T) \leq \sup \abs{\spec(T)} = \norm{T}\leq C_0. 
\end{equation*}
In the following, we assume $ \lambda_{\mathrm{spec}}^{-1} \geq 0$ and postpone the proof to later part of this section (Lemma \ref{lem:lambda_positive}).

Since $K_\rho$ is no longer symmetric, its spectrum is no longer a subset of $\R$, and $\sup\!\spec (K_\rho)$ is not well-defined.
Thus, our goal now is $\dist(1,\spec(K_\rho))>0$.
For a bounded operator $T$, the spectrum is a subset of the closure of \emph{numerical range}, which is the image of the unit sphere, i.e.\ the set of $\langle F, TF\rangle \subset \C$ with $\norm{F}=1$.
Since the numerical range is convex (see e.g.\ Kato \cite[Chapter V, Section 3.2]{Kato}), it suffices to show that the real part of numerical range is bounded away from $1$ uniformly in the cutoff threshold $R$.
\begin{lemma}
    \label{lem:sup_spec_K_rho_bound}
    Assume $C_{\rho_0}<\infty$ for some $\rho_0>0$ and $z\in(0,\lambda_{\mathrm{spec}}^{-1})$.
    Then, there exist $\rho \in (0,\rho_0)$ and such that for all $F\in L^2(C_\mu^!)$ with $\norm{F}_{L^2(C_\mu^!)}=1$,
    \begin{equation}
        \mathsf{Re}\langle F, K_\rho F \rangle \leq z (\lambda_{\mathrm{spec}}^{-1} + C_\rho - C_0) <1.
    \end{equation}
\end{lemma}

\begin{proof}
    We first establish a bound on the real part of the numerical range $\mathsf{Re}\langle F, K_\rho F \rangle \leq z (\lambda_{\mathrm{spec}}^{-1} + \lambda_\rho^{-1})$ for all $\rho>0$ and a suitably defined $\lambda_\rho^{-1}$.
    We then show that $\lambda_\rho^{-1} \leq C_\rho - C_0 \to 0$ as $\rho \to 0$, and the lemma follows.
    Let us stress that the constant $\lambda_\rho^{-1}$ depends in general on $\Lambda, R$ from \eqref{eq:K_rho_def_new}, but the bound $C_\rho-C_0$ does not.

    The bound on the numerical range is established using the idea of Kondratiev et al.\ \cite{KKO}.
    Let $F\in\D$, which implies that for all $\eta\in\NN,\,F(\cdot,\eta) \in L_c^\infty(\R^d, \dd x) \subset L^2(\R^d, \dd x)$.
    Define an auxiliary symmetric operator $\mathsf{T}$ on $L^2(\R^d, \dd x)$ with integral kernel
    \begin{equation*}
        T(x,y) = \Bigl(\mathsf{cosh}\bigl( \rho (\psi(x) - \psi(y)) \bigr) -1 \Bigr) (\e^{-v(x-y)} -1),
    \end{equation*}
    where $\psi$ is taken from the the definition of $K_\rho$, cf.\ \eqref{eq:K_rho_def_new}.
    Analogous to $\lambda_{\mathrm{spec}}$, we denote the supremum of its numerical range as
    \begin{equation}
        \label{eq:lambda_rho}
        \lambda_\rho^{-1} \coloneqq \sup_{\substack{f \in L^2(\dd x) \\ \norm{f}=1}} \int_{\R^d} \int_{\R^d}  f(x)^\ast f(y) T(x,y) \,\dd y \, \dd x.
    \end{equation}
    We proceed by comparing the numerical range of $K_\rho$ and $\mathsf{T}$: a straightforward computation shows
    \begin{align*}
        \mathsf{Re}\langle F, K_\rho F \rangle & = \int_\NN \int_{\R^d} \int_{\R^d} z^2\,\e^{-H(x\mid\eta)} F(x,\eta)^\ast \e^{-H(y\mid\eta)} F(y,\eta) T(x,y) \,\dd y \, \dd x \, \mu(\dd \eta) \\
        & \quad + \langle F,KF\rangle \\
        & = \int_\NN z^2 \langle \e^{-H(\cdot \mid \eta)} F, \mathsf{T} \e^{-H(\cdot \mid \eta)} F \rangle_{L^2(\dd x)} \mu(\dd \eta) + \langle F,KF\rangle.
    \end{align*}
    The integrand in the first term can be bounded using $\lambda_\rho^{-1}$: write $G = \e^{-H(\cdot \mid \eta)} F$,
    \begin{align*}
        \langle G, \mathsf{T} G \rangle_{L^2(\dd x)} &= \Bigl\langle \frac{G}{\norm{G}_{L^2(\dd x)}}, \mathsf{T} \frac{G}{\norm{G}_{L^2(\dd x)}} \Bigr\rangle_{L^2(\dd x)} \norm{G}_{L^2(\dd x)}^2 \\
        & \leq \lambda_\rho^{-1} \norm{G}_{L^2(\dd x)}^2.
    \end{align*}
    Using the fact that the potential is nonnegative, we have the bound
    \begin{equation*}
        \int_\NN z \norm{\e^{-H(\cdot \mid \eta)} F}_{L^2(\dd x)}^2 \mu (\dd \eta) \leq \norm{F}^2_{L^2(C_\mu^!)}.
    \end{equation*}
    Together, we obtain the desired numerical range bound
    \begin{equation*}
        \mathsf{Re}\langle F, K_\rho F \rangle \leq z (\lambda_{\mathrm{spec}}^{-1} + \lambda_\rho^{-1}) \norm{F}^2_{L^2(C_\mu^!)}.
    \end{equation*}
    The bound is extended to $L^2(C_\mu^!)$ in the obvious way through approximation.

    The bound $\lambda_\rho^{-1} \leq C_\rho - C_0$ follows from the observation $\mathsf{cosh}\bigl( \rho \psi(x)-\psi(y) \bigr) -1 \leq \mathsf{cosh}\bigl( \rho \abs{x-y} \bigr) -1 \leq \e^{\rho\abs{x-y}}-1$ and
    \begin{align*}
        \abs{\lambda_\rho^{-1}} & \leq \sup_{\substack{f \in L^2(\dd x) \\ \norm{f}=1}} \int \int \abs{f(x)} \abs{f(y)} (\e^{\rho\abs{x-y}}-1) |\e^{-v(x-y)} -1| \,\dd y \, \dd x \\
        & = \sup_{\substack{f \in L^2(\dd x) \\ \norm{f}=1}} \int \int \abs{f(x)} \abs{f(x-y)} \,\dd x\, (\e^{\rho\abs{y}}-1) |\e^{-v(y)} -1| \,\dd y \\
        & \leq \sup_{\substack{f \in L^2(\dd x) \\ \norm{f}=1}} (C_\rho-C_0) \norm{f}_{L^2(\dd x)}^2 = (C_\rho-C_0),
    \end{align*}
    where we have used Cauchy-Schwarz inequality in the last inequality.
    The limit $C_\rho-C_0\to 0 $ follows from dominated convergence theorem under the assumptions $\rho<\rho_0$ and $C_{\rho_0}<\infty$.
\end{proof}

This argument can be adapted to show that $\lambda_{\mathrm{spec}}^{-1}, \lambda_\rho^{-1}\geq 0$.
We illustrate the idea with $\lambda_{\mathrm{spec}}$.

\begin{lemma}
    \label{lem:lambda_positive}
    For radial pair potential $v$ satisfying $C_0<\infty$, we have $\lambda_{\mathrm{spec}}^{-1} \geq 0$.
\end{lemma}

\begin{proof}
    We show that there exists a family of functions $(f_\epsilon)_{\epsilon>0}$ such that the corresponding sequence of integrals in \eqref{eq:lambda_spec_def} approaches zero as $\epsilon \to 0$.
    Then, $\lambda_{\mathrm{spec}}^{-1}$ is the supremum over a set containing $0$ as a limit point, and hence $\lambda_{\mathrm{spec}}^{-1}\geq 0$.

    Let $f_\epsilon = |B_\epsilon|^{-\frac{1}{2}} \1_{B_\epsilon}$, where $B_\epsilon$ is a ball centered at the origin with radius $\epsilon$ and $|\cdot|$ denotes its volume with respect to Lebesgue measure.
    Then $y \mapsto \int f_\epsilon(x) f_\epsilon(x-y) \dd x $ is supported on $B_{2\epsilon}$.
    Hence,
    \begin{align*}
        & \Bigl\vert \int_{\R^d} \int_{\R^d}  f_\epsilon(x) f_\epsilon(y) (\e^{-v(x-y)} -1) \,\dd y \, \dd x \Bigr\vert \\
        & \quad \leq \int_{\R^d} \int_{\R^d} \bigl\vert f_\epsilon(x) f_\epsilon(y) (\e^{-v(x-y)} -1) \bigr\vert \,\dd y \, \dd x \\
        & \quad = \int_{\R^d} \int_{\R^d} \bigl\vert f_\epsilon(x) f_\epsilon(x-y) \dd x \, \1_{B_{2\epsilon}}(y) (\e^{-v(y)} -1) \bigr\vert \,\dd y \\
        & \quad \leq \norm{f_\epsilon}_{L^2(\dd x)} \int \1_{B_{2\epsilon}}(y) \bigl\vert (\e^{-v(y)} -1) \bigr\vert \,\dd y \to 0 \quad \text{as} \quad \epsilon \to 0,
    \end{align*}
    where in the last inequality we have used $C_0<\infty$ to justify the dominated convergence theorem, and Cauchy-Schwarz inequality,
    \begin{equation*}
        \int_{\R^d} | f_\epsilon(x) f_\epsilon(x-y) | \dd x \leq \biggl( \int_{\R^d} |f_\epsilon(x)|^2 \dd x \int_{\R^d} |f_\epsilon(x-y)|^2 \dd x \biggr)^{\frac{1}{2}} = \norm{f_\epsilon}_{L^2(\dd x)}. \qedhere
    \end{equation*}
\end{proof}

Let $(A_0,\dom(A_0))$ be the closure of $(A_0,\D)$.
It is now an easy consequence of the Kato-Rellich theorem that $(A,\D)$ is essentially self-adjoint, and the domains of the closures coincide, $\dom(A_0)=\dom(A)$.
Furthermore, it follows from Lemma \ref{lem:K_rho_bound} that $0$ is not in the closure of the numerical range of $A$, which will allow us to bound its inverse.

\begin{prop}
    \label{prop:A_ESA_Spec_Gap}
    The operator $(A,\D)$ is essentially self-adjoint.
    For $z\in(0,\lambda_{\mathrm{spec}})$, its closure $(A,\dom (A))$ has a bounded inverse 
    \begin{equation}
        \label{eq:A_spec_bound}
        \norm{A^{-1}}\leq (1-z\lambda_{\mathrm{spec}}^{-1})^{-1}.
    \end{equation}
\end{prop}

\begin{proof}
    By the Kato-Rellich theorem, $(A,\dom(A))$ is a bounded perturbation of the self-adjoint operator $(A_0,\dom(A_0))$ and hence self-adjoint.

    For the inequality \eqref{eq:A_spec_bound}, we just need to check the condition of \cite[Chapter V, Theorem 3.2]{Kato} , namely that the operator $A$ is closed, $0$ lies outside its numerical range, and the corresponding deficiency index is zero, i.e.\ $\mathsf{dim}\bigl( (\ran (A-\zeta))^\perp \bigr) = 0$ when $\zeta=0$.
    
    Since $(A,\dom(A))$ is self-adjoint, it follows that it is closed and the deficiency index is $0$ for all $\zeta$ outside of its numerical range, see Kato \cite[Chapter V, Theorem 3.16]{Kato}.
    By Lemma \ref{lem:sup_spec_K_rho_bound} and the identity $A=\Ldiag+1-K$, we have for all $F\in \dom(A)$ with $\norm{F}=1$,
    \begin{equation*}
        \langle F, A F \rangle \geq 1-z\lambda_{\mathrm{spec}}^{-1}>0.
    \end{equation*}
    In particular, $0$ is not in the numerical range of $(A,\dom(A))$.
    The inequality \eqref{eq:A_spec_bound} now follows from Kato \cite[Chapter V, Theorem 3.2]{Kato}.
\end{proof}

Lemma \ref{lem:K_rho_bound} implies $\dist(0,\spec(A))\geq 1-zC_0$.
Combined with Lemma \ref{lem:fiber_commutation}, the program described in Section \ref{sec:Witten_Laplacian_method}, which controls the operator norms, can be carried out with minor modifications to prove a weaker version of Theorem \ref{thm:main}.
This version of Theorem \ref{thm:main} has the factor $(1-zC_\rho)^{-1}$ in place of $(1-z(\lambda_{\mathrm{spec}}^{-1} + c_0))^{-1}$ and is valid for $z\in(0,C_\rho^{-1})$.
However, in Section \ref{sec:CT}, we continue with the approach that controls the numerical range instead, allowing us to utilize the condition \eqref{eq:KKO_condition} of Kondratiev, Kuna and Ohlerich \cite{KKO} to its full potential.

Furthermore, with deficiency index $0$, we get that spectrum is a subset of closure of numerical range, also by Kato \cite[Chapter V, Theorem 3.2]{Kato}. 
Thus, $\dist(0,\spec(A))\geq 1-z\lambda_{\mathrm{spec}}^{-1}$, so we can indeed have $\dist(0,\spec(A))>0$ by controlling the supremum of spectrum of $K$, as claimed in Section \ref{sec:Coer_Id}.
But since the distance to numerical range already provides us with a better bound on the resolvent, neither $\dist(0,\spec(A))>0$ nor $\dist(0,\spec(A_\rho))>0$ are used directly in the rest of the proof.

\section{Decay of correlations} \label{sec:DoC}
In this section we prove both our main results, Theorems \ref{thm:main_Cov_Id} and \ref{thm:main}, which are the subject of Sections \ref{sec:Cov_Id} and \ref{sec:CT} respectively.
Since we have established essential self-adjointness for all the operators we work with, we denote the closure with the same letters and its domain simply with $\dom(\cdot)$. 

\subsection{Covariance identity} \label{sec:Cov_Id}
Let $\norm{\cdot}_{g,D}$ be the graph norm with respect to $D$.
Until now we have only applied $D$ on $\F\cup\mathscr{FC}_b$ and we haven't justified the choice of the domain $\eqref{eq:dom_D}$.
Let us show, in the next two lemmas, that the closure of $(D,\F)$ is indeed $(D,\dom(D))$.
The first lemma establishes the integration by parts formula on the dense subset $\D$.
\begin{lemma}
    \label{lem:IbP}
    Let $(D^\ast,\D)$ be given by \eqref{eq:Skorohod_def}.
    Then $D^\ast\D \subset L^2(\mu)$ and for $f\in \dom(D), G\in\D$, we have the \emph{integration by parts formula}
    \begin{equation}
        \label{eq:IbP}
        \langle Df, G \rangle_{L^2(C_\mu^!)} = \langle f, D^\ast G \rangle_{L^2(\mu)}.
    \end{equation}
    Furthermore, for $f\in\F$, $D^\ast D f = L f$.
\end{lemma}

\begin{proof}
    Since $D^\ast$ is linear, we can assume without loss of generality that $G = g\otimes h$, where $g \in L^\infty_c(\R^d),\,h\in\Fcount$.
    Let $\Lambda_g$ be the base of $g$,
    \begin{align*}
        & (D^\ast G) (\eta) = \sum_{x\in\eta} G(x,\eta-\delta_x) - \int_{\R^d} z \e^{-H(x\mid\eta)} G(x,\eta) \dd x \\
        & \leq \norm{h}_{\infty} \norm{g}_\infty (N_{\Lambda_g}(\eta) + |\Lambda_g|).
    \end{align*}
    By Ruelle's bound for $\mu$, it is now straightforward to see that $D^\ast \D \subset L^2(\mu)$.

    Let $f \in \dom(D)$ and $G\in\D$. 
    By the GNZ equation \eqref{eq:GNZ} and the Fubini theorem,
    \begin{align*}
        & \langle f, D^\ast G \rangle_{L^2(\mu)} = \int_\NN \Bigl(\int f(\eta) G (x,\eta-\delta_x) \eta(\dd x) - \int_{\R^d} f(\eta)G(x,\eta) z\,\e^{-H(x\mid\eta)} \dd x \Bigr)\mu(\dd \eta)\\
        & \quad = \int_{\R^d} \int_\NN G(x,\eta)D_xf(\eta) \,z\,\e^{-H(x\mid\eta)} \mu(\dd\eta) \dd x = \langle Df,G \rangle_{L^2(C_\mu^!)}.
    \end{align*}

    For the identification with the generator $L$, we first show that $D\F\subset \D$.
    Let $f = g(N_{B_1}(\cdot),\dots,N_{B_m}(\cdot))\in\F$. We need to show that
    \begin{equation}
        \label{eq:g_plus_a_point}
        \Bigl[(x,\eta) \mapsto g\bigl(N_{B_1}(\eta+\delta_x),\dots,N_{B_m}(\eta+\delta_x)\bigr)\Bigr] \in \D.
    \end{equation}
    This is clearly the case.
    Indeed, we only need to consider the $2^m$ cases characterised by $\1_{B_i}(x),\,i=1,\dots,m$, which is most conveniently indexed by $m$ bits.
    Let $j=(j_1,\dots,j_m)\in\{0,1\}^m$ be an $m$-bit binary index, define
    \begin{align*}
        h_j(x) &= \biggl(\prod_{k\colon j_k=0}(1-\1_{B_k}(x)) \biggr) \biggl( \prod_{k\colon j_k=1}\1_{B_k}(x) \biggr) \in L^\infty_c(\R^d) \\
        g_j\bigl(N_{B_1}(\cdot),\dots,N_{B_m}(\cdot)\bigr) &= g\bigl(N_{B_1}(\cdot)+j_1,\dots,N_{B_m}(\cdot)+j_m\bigr) \in \Fcount.        
    \end{align*}
    The function $h_j$ equals $1$ if and only if $\1_{B_i}(x)=j_i$.
    The mapping \eqref{eq:g_plus_a_point} can be written as the sum $\sum_{j\in\{0,1\}^m} h_j(x) g_j\bigl(N_{B_1}(\eta),\dots,N_{B_m}(\eta)\bigr) \in \D$.
    The identification $D^\ast D f= Lf$ for $f\in \F$ now follows from straightforward computation.
\end{proof}

\begin{rem}
    The operator $D^\ast$ is closable via standard argument, see e.g.\ \cite[Proposition 3.1.2]{Privault_Book}, and the integration by parts formula \eqref{eq:IbP} can be extended to the domain of its closure.
\end{rem}
\begin{rem}
    We mention that similar integration by part formula \eqref{eq:IbP} and covariance identity with $L$, \eqref{eq:Cov_Id_intro_0} with unfinished proofs can be found in a work-in-progress of Last and Szekli \cite{Last_Szekli}.
    The proof of the integration by part \eqref{eq:IbP} presented above is entirely ours and the derivation of \eqref{eq:Cov_Id_intro_0} is standard in stochastic analysis, see e.g.\ \cite[Section 4.4]{Privault_Book}.
\end{rem}

\begin{lemma}
    \label{lem:D_closure}
    The closure of $(D,\F)$ coincides with $(D,\dom(D))$.
\end{lemma}

\begin{proof}
    The closability of $(D,\F)$ follows from the integration by parts formula, see e.g.\ \cite[Proposition 3.1.2]{Privault_Book}.

    The operator $(D,\dom(D))$ is closed.
    Indeed, let $f_n \in \dom(D)$ such that $f_n\to f$ in $L^2(\mu)$ and $Df_n \to G$ in $L^2(C_\mu^!)$.
    Passing to subsequence if necessary, we may assume that $f_n \to f$ $\mu$-a.e.\ , say off the null set $\mathcal{N}$.
    For any bounded Borel $B\subset \R^d$, by the GNZ equation \eqref{eq:GNZ},
    \begin{align*}
        & \int_B \int_\NN | f_n(\eta+\delta_x) - f(\eta+\delta_x)|^2 \1_\mathcal{N} (\eta + \delta_x) z\,\e^{-H(x\mid\eta)} \mu(\dd \eta) \dd x \\
        & = \int_\NN N_B(\eta) | f_n(\eta) - f (\eta)|^2 \1_\mathcal{N}(\eta) \mu(\dd \eta) = 0.
    \end{align*}
    This yields $Df_n \to Df$ in $L^2(C_\mu^!)$, i.e.\ $Df = G$ and $f \in \dom(D)$, and hence $(D,\dom(D))$ is closed.
    Hence the quadratic form $\mathcal{E} = \langle D \,\cdot\,, D\, \cdot \rangle_{L^2 (C_\mu^!)}$ with domain $\dom(D)$ is closed and positive, and there exists a unique self-adjoint operator $L^\prime$ with $\dom(L^\prime) \subset \dom(D) = \dom((L^\prime)^{1/2})$, see e.g.\ Reed and Simon \cite[Theorem VIII.15]{ReedSimonI} and Kato \cite[Chapter VI, Theorem 2.23]{Kato}.

    The operator $L^\prime$ is an extension of $(L,\F)$.
    Indeed, let $f \in \dom(L^\prime), g \in \F \subset \dom(D)$, then by Lemma \ref{lem:IbP},
    \begin{equation*}
        \langle L^\prime f, g \rangle_{L^2(\mu)} = \mathcal{E}(f,g) = \langle D f, D g \rangle_{L^2(C_\mu^!)} = \langle f, D^\ast D g \rangle_{L^2(\mu)} = \langle f, L g \rangle_{L^2(\mu)}.
    \end{equation*}
    Since this holds for all $f\in\dom(L^\prime)$, we have $g\in\dom((L^\prime)^\ast)=\dom(L^\prime)$ and $(L^\prime)^\ast g = L^\prime g = L g$.
    However, since $(L,\F)$ is essentially self-adjoint by a straightforward modification of the proof of Lemma \ref{lem:core_switching}, $(L^\prime,\dom(L^\prime))$ coincides with the Friedrich extension of $(L,\F)$.
    The quadratic form corresponding to the Friedrich extension has the domain $\overline{\F}^{\norm{\cdot}_{g,D}}$, hence,
    \begin{equation*}
        \dom(D) = \dom((L^\prime)^{\frac{1}{2}}) = \overline{\F}^{\norm{\cdot}_{g,D}}. \qedhere
    \end{equation*}
\end{proof}

\begin{rem}
    We are essentially using the fact that essential self-adjointness of $(L,\F)$ implies Markov uniqueness, i.e.\ there exists at most one Dirichlet form extending the pre-Dirichlet form corresponding to $(D,\F)$, whose generator also extends $(L,\F)$. 
    Furthermore, by the same argument as Lemma \ref{lem:core_switching}, we know that $L^\prime$ is also the closure of $(L,\mathscr{FC}_b)$, hence $\mathcal{E}$ is actually the Dirichlet form considered by Kondratiev and Lytvynov \cite{Kondratiev_Lytvynov_2005}, and we can identify the form closure of $\mathscr{FC}_b$ with $\dom(D)$.
\end{rem}

The extremality of the Gibbs measure is used to ensure that the kernel of $L$ consists only of constant functions.
\begin{lemma}
    \label{lem:injectivity_L}
    Let $\mu$ be an extremal Gibbs measure.
    For $f\in\dom(D),\,g\in\dom(L)$, we have $\langle D f, D g \rangle_{L^2(C_\mu^!)} = \langle f, L g \rangle_{L^2(\mu)}$.
    Furthermore, the kernel of $L$ consists only of constant functions, $\ker L = \C 1$.
\end{lemma}

\begin{proof}
    By the preceding remark, $\mathcal{E}(f,g) = \langle D f, D g \rangle_{L^2(C_\mu^!)}$ is the Dirichlet form considered by Kondratiev and Lytvynov, and $(L,\dom(L))$ the corresponding generator, hence $\langle D f, D g \rangle_{L^2(C_\mu^!)} = \langle f, L g \rangle_{L^2(\mu)}$ follows directly.

    Let $f\in\ker L$, then,
    \begin{equation*}
        0 = \langle f, Lf  \rangle_{L^2(\mu)} = \langle D f, D f \rangle_{L^2(C_\mu^!)} = \norm{Df}_{L^2(C_\mu^!)}.
    \end{equation*}
    Hence $\ker L \subset \ker D$, and the latter consists of only constant functions by the proof of \cite[Corollary 5.1]{Kondratiev_Lytvynov_2005}.
\end{proof}

\begin{lemma}
    \label{lem:A_L_intertwine}
    If $f\in\dom(D)$ such that $L f \in \dom(D)$, then $Df\in \dom(A)$ and the intertwining identity holds $ADf=DLf$.
\end{lemma}

\begin{proof}
    By construction, we have the intertwining on the core: by Lemma \ref{lem:IbP}, for $f\in \F$, $ADf = DD^\ast Df = DL f$.
    Let $f\in \dom(D), G \in \D$.
    Let $f_n\in\F$ such that $f_n\to f$ in graph norm of $L$.
    Observe that since $\norm{D(f_n-f)}^2 = \langle f_n-f,L(f_n-f)\rangle \leq \norm{f_n-f}\norm{L(f_n-f)}$, we have that $f_n\to f$ in graph norm of $D$ too.
    By Lemma \ref{lem:IbP}, we can extend the intertwining identity,
    \begin{align*}
        &\langle A G, D f \rangle = \lim_{n\to \infty} \langle AG, Df_n \rangle = \lim_{n\to \infty} \langle G, AD f_n \rangle = \lim_{n\to \infty} \langle G, DL f_n \rangle \\
        & \quad = \lim_{n\to \infty} \langle D^\ast G, L f_n \rangle = \langle D^\ast G, Lf \rangle = \langle G, DL f\rangle.
    \end{align*}
    Since this holds for all $G\in\D$, which is a core for $A$, we have that $Df\in\dom(A^\ast)=\dom(A)$ and $A^\ast Df = AD f = DLf$.
\end{proof}

\begin{coro}
    \label{coro:inverse_intertwine}
    Assume that $z\in(0,\lambda_{\mathrm{spec}})$, $\mu \in \mathcal{G}(z)$ is an extremal Gibbs measure.
    Let $L^{-1}$ be the pseudo-inverse of $L$, defined on $\ran(L)$.
    For $f\in\dom(D)$ we define $\bar f := f - \mu(f)$.
    Then, $A^{-1} D \bar f = D L^{-1} \bar f$.
\end{coro}

\begin{proof}
    From the proof of Lemma \ref{lem:injectivity_L} we know that $\bar f \in (\ker L)^\perp$.
    By \cite[Corollary 5.1]{Kondratiev_Lytvynov_2005}, $0$ is an isolated eigenvalue of $L$, hence $\ran L$ is closed and equals $(\ker L)^\perp$.
    Hence, by Lemma \ref{lem:injectivity_L}, $L^{-1} \bar f$ is well-defined.

    We now apply Lemma \ref{lem:A_L_intertwine} to $L^{-1} \bar f$,
    \begin{equation*}
        D \bar f = D L L^{-1} \bar f = A D L^{-1} \bar f.
    \end{equation*}
    By Proposition \ref{prop:A_ESA_Spec_Gap}, $A^{-1}$ exists and is a bounded operator, and the desired result follows.
\end{proof}

Theorem \ref{thm:main_Cov_Id} now follows immediately.

\begin{proof}[Proof of Theorem \ref{thm:main_Cov_Id}]
    The existence of the bounded inverse is proved in Proposition \ref{prop:A_ESA_Spec_Gap}.
    
    For the covariance identity, note that $D (f-\mu(f)) = Df$.
    The results in this section justify the identity \eqref{eq:Cov_Id_intro_0}.
    Indeed, we have showed in Lemmas \ref{lem:D_closure} and \ref{lem:injectivity_L} that $L^{-1}\bar f$ is well-defined, and $\langle L \,\cdot\,, \cdot\rangle$ is actually the Dirichlet form considered by Kondratiev-Lytvynov, with the domains properly identified.
    The covariance identity now follows from the intertwining identity in Corollary \ref{coro:inverse_intertwine}.
\end{proof}

\subsection{Combes-Thomas-type estimate} \label{sec:CT}
We carry out the Combes-Thomas-type estimate in this section.
This mainly includes conjugating the operator $A$ with an exponential weight $\e^{\rho \psi}$, where $\psi$ measures the distance to a reference set with a cutoff, and controlling its effect on the bound \eqref{eq:A_spec_bound}.
We start by showing that the operator $A_0$ commutes with the exponential weight.

\begin{lemma}
    \label{lem:fiber_commutation}
    Let $\psi=\min \{\mathsf{dist}(\cdot,\Lambda),R\}$, where $\dist$ is the Euclidean distance on $\R^d$, $\Lambda\subset \R^d$ bounded measurable, and $R>0$.
    Then, for $\rho>0$,
    \begin{equation}
        \label{eq:conjugated_A}
        A_\rho \coloneqq \e^{\rho \psi} A \e^{-\rho \psi} = A_0 - K_\rho.
    \end{equation}
\end{lemma}

\begin{proof}
    For the commutation with multiplication operators $M=\e^{\rho\psi}$, we first note that this is true on the core $\D$.
    Indeed, for $f\otimes h \in \D$, where $f\in L_c^\infty (\R^d), h\in\Fcount$, we have the ``diagonality'' of $\Ldiag$, i.e.\ $(A_0 f\otimes h) (x,\eta) = f(x) \bigl(L_x h(\eta) + h(\eta)\bigr)$.
    Furthermore, $\psi$ is bounded, thus $Mf \in L^\infty_c(\R^d)$, and $M^{-1} A M f\otimes h = A_0 f\otimes h$ and this extends to the whole of $\D$ by linearity.

    Let $F \in \dom(A_0)$, and $F_n\to F$ in the graph norm of $A_0$ as $n\to\infty$. Since the multiplication operator $M=\e^{\rho\psi}$ is bounded, we have $MF_n \to MF$ in $L^2(\mu)$ as $n\to\infty$.
    Then, by closedness of $(A_0,\dom(A_0))$, as $n\to\infty$,
    \begin{equation*}
        A_0 M F_n = M A_0 F_n \to M A_0 F =: A_0 M F.
    \end{equation*}
    Hence $MF\in\dom(A_0)$ and $A_0 M = M A_0$ and \eqref{eq:conjugated_A} follows.
\end{proof}

The identity \eqref{eq:conjugated_A} allows us to apply the same argument as in Proposition \ref{prop:A_ESA_Spec_Gap}.

\begin{coro}
    \label{coro:A_rho_inverse_bound}
    Assume $C_{\rho_0}<\infty$ for some $\rho_0>0$ and $z\in(0,\lambda_{\mathrm{spec}}^{-1})$.
    Then, there exists $\rho \in (0,\rho_0)$ such that $z(\lambda_{\mathrm{spec}}^{-1} + C_\rho-C_0)<1$.
    Furthermore, for any bounded measurable $\Lambda$, $A_\rho$ defined in \eqref{eq:conjugated_A} has bounded inverse,
    \begin{equation}
        \label{eq:resolvent_A_rho_bound}
        \norm{A_\rho^{-1}} \leq (1- z(\lambda_{\mathrm{spec}}^{-1} + C_\rho-C_0))^{-1}.
    \end{equation} 
\end{coro}

\begin{proof}
    As before, we apply \cite[Chapter V, Theorem 3.2]{Kato}, with the additional difficulty that $A_\rho$ is no longer self-adjoint.
    Since $K_\rho$ is bounded and $A_0$ is closed, $A_\rho$ is closed too.
    From Lemmas \ref{lem:K_rho_bound} and \ref{lem:fiber_commutation}, there exists $\rho \in (0,\rho_0)$ such that $z(\lambda_{\mathrm{spec}}^{-1} + C_\rho-C_0)<1$ holds.
    Togther with $A_0\geq 1$, this implies that for all $F\in \dom(A)$ with $\norm{F}=1$,
    \begin{equation*}
        \mathsf{Re}\langle F, A_\rho F \rangle \geq (1- z(\lambda_{\mathrm{spec}}^{-1} + C_\rho-C_0))^{-1} >0,
    \end{equation*}
    in particular, $0$ is not in the numerical range and the kernel is trivial, $\ker A_\rho = \{0\}$.

    By Kato \cite[Chapter IV, Theorem 5.2]{Kato}, trivial kernel implies that $A_\rho$ has closed range.
    For operators with closed range, the deficiency index of its adjoint equals dimension of its kernel, see Kato \cite[Chapter IV, Theorem 5.13]{Kato}, hence $A_\rho^\ast = A_0 - K_\rho^\ast$ has deficiency index zero.
    Observe that since $\mathsf{Re}\langle F, K_\rho F \rangle = \mathsf{Re}\langle K_\rho F, F \rangle = \mathsf{Re}\langle F, K_\rho^\ast F \rangle$, the same argument can be applied to $A_\rho^\ast$ to show that the deficiency index of $A$ is zero.
    This again allows the application of \cite[Chapter V, Theorem 3.2]{Kato} and concludes the proof.
\end{proof}

We conclude with the proof of the Theorem \ref{thm:main}.

\begin{proof}[Proof of Theorem \ref{thm:main}]
    The proof now follows exactly as discussed in the beginning of Section \ref{sec:operators}.
    Indeed, let $f,g\in\dom(D)$ be local functions and $\Lambda_f,\Lambda_g$ be bounded Borel sets such that $f = f(\cdot\mid_{\Lambda_f}), g=g(\cdot\mid_{\Lambda_g})$.
    Starting from the covariance identity from Theorem \ref{thm:main_Cov_Id} and using the symmetry of $M=\e^{\rho\psi}$, with $\psi=\min \{\mathsf{dist}(\cdot,\Lambda_f),R\}$ for some $R>0$,
    \begin{equation*}
        \Cov_\mu(f,g) = \langle A_\rho^{-1} M D f, M^{-1} D g \rangle_{L^2(C_\mu^!)}.
    \end{equation*}
    Observe that $D_x f = 0$ for all $x \notin \Lambda_f$, and hence $M Df = Df$.
    For sufficiently large $R>0$, we have $M^{-1}=\e^{-\rho\psi}\leq\e^{-\rho\,\dist(\Lambda_g,\Lambda_f)}$.
    Combining these with the bound \eqref{eq:resolvent_A_rho_bound} yields
    \begin{equation*}
        \Cov_\mu(f,g) \leq \frac{\e^{-\rho\,\dist(\Lambda_g,\Lambda_f)}}{1-z(\lambda_{\mathrm{spec}}^{-1} + C_\rho-C_0)} \norm{D f}_{L^2(C_\mu^!)}  \norm{D g}_{L^2(C_\mu^!)}. \qedhere
    \end{equation*}
\end{proof}

\bigskip
\subsection*{Disclosure of AI usage}
The author had used the assistance of LLM for various tasks, including discussion for understanding of standard or known results, literature research, checking for some calculations and discussion of proof strategies.
More specifically, the author gave \texttt{Claude Fable 5} the overall proof strategy for a partial result, and the fact that the operator $DD^\ast$ is not a suitable choice.
The result was an observation that led to the construction of the operator $A$ and the connection with measurable fields, and a proof for the aforementioned partial result.
The partial result is the weaker version using the operator norm of $K_\rho$ as the bound and based on the spectral gap result of Kondratiev and Lytvynov \cite{Kondratiev_Lytvynov_2005}.
The authors have worked on improving the result, with the usage of \texttt{Claude Sonnet 5} and \texttt{Claude Opus 4.8} limited to discussion of known results and searching for literature.
The author has written down the proofs in such a way that connects better with known or standard results, and replaced non-standard proofs with our own as much as possible.
Most of the non-standard proofs are replaced as a result of the efforts of improving the result, by using the bound on numerical range instead of the operator norm, based on the result of Kondratiev, Kuna and Ohlerich \cite{KKO}.
The authors take full responsibility for the content presented.

\bigskip
\subsection*{Acknowledgements.} 
This work is supported by the Deutsche Forschungsgemeinschaft (DFG, German Research Foundation) – TRR 352 – project number 470903074. The author thanks Markus Heydenreich and Sabine Jansen for insightful comments, discussions and guidance. The author also thanks Severin Schraven, Riccardo Panza, Francois Visconti, Sebastian Stengele, André Schlichting for helpful discussions.

\bibliography{references_cleaned.bib}{}
\bibliographystyle{amsplain}

\end{document}